\documentclass[sigconf, nonacm]{acmart}

\usepackage{pvldb}
\usepackage{placeins}
\usepackage{algorithm}
\usepackage[noEnd=true,indLines=true]{algpseudocodex}
\usepackage{xspace}
\usepackage{amsmath}
\usepackage{enumitem}
\usepackage{subcaption}
\newcommand{\stitle}[1]{\vspace{0.6mm}\noindent{\bf #1.}}

\newcommand{\ours}{\textsf{TIGER}\xspace} 

\newcommand{\ef}{\ensuremath{\mathit{ef}}\xspace}
\newcommand{\ep}{\ensuremath{\mathit{ep}}\xspace}

\newtheorem{theorem}{Theorem}
\newtheorem{example}[theorem]{\bfseries \textit{Example}}

\renewcommand\vldbdoi{XX.XX/XXX.XX}
\renewcommand\vldbpages{XXX-XXX}

\renewcommand\vldbavailabilityurl{https://github.com/wjy-yy/TIGER}

\begin{document}
\title{\ours: Traversal-Informed Graph Enhancement with Query-Adaptive Search for OOD Vector Queries}

\author{Junyao Wang}
\orcid{0009-0005-0034-2582}
\affiliation{%
  \institution{Hong Kong Polytechnic University}
  \city{Hong Kong SAR}
  \country{China}
}
\email{junya.wang@connect.polyu.hk}

\author{Xirui Liu}
\orcid{0009-0009-9476-0062}
\affiliation{%
  \institution{Hong Kong Polytechnic University}
  \city{Hong Kong SAR}
  \country{China}
}
\email{xirui.liu@connect.polyu.hk}

\author{Chen Feng}
\orcid{0000-0002-5495-8500}
\affiliation{%
  \institution{Hong Kong Polytechnic University}
  \city{Hong Kong SAR}
  \country{China}
}
\email{chenfeng@polyu.edu.hk}

\author{Panagiotis Karras}
\orcid{0000-0003-0509-9129}
\affiliation{%
  \institution{University of Copenhagen}
  \city{Copenhagen}
  \country{Denmark}
}
\email{piekarras@gmail.com}

\author{Jieming Shi}
\orcid{0000-0002-0465-1551}
\affiliation{%
  \institution{Hong Kong Polytechnic University}
  \city{Hong Kong SAR}
  \country{China}
}
\email{jieming.shi@polyu.edu.hk}

\begin{abstract}
Graph-based approximate nearest-neighbor search (ANNS) suffers substantial performance degradation when query vectors are out-of-distribution (OOD)—from a distribution different from that of the base vectors—as commonly occurs in cross-modal retrieval. Existing methods use historical queries to enhance graph indexes but rely primarily on structural criteria, overlooking actual graph traversal behavior and opportunities to optimize online search. 
We propose \ours, a traversal-informed approach that exploits historical queries for both graph indexing and online search. We observe that, even for OOD queries, some nearest neighbors are readily reachable, while finding others accounts for much of the search cost. Thus, we develop a traversal-guided connectivity enhancement technique that identifies and bridges easily reachable and difficult-to-reach nearest neighbors by replaying the search processes.
We further develop a utility-based edge selection technique that retains high-utility edges based on their observed contribution to search. 
For online search, we introduce query-adaptive search-state initialization using the nearest neighbors of similar historical queries, together with a distance cutoff and a progress-based stopping rule to reduce unnecessary graph exploration. 
Extensive experiments on large-scale real-world datasets demonstrate that \ours significantly improves the efficiency and accuracy. At Recall@100 of $0.95$, \ours achieves up to $2.3\times$ the query throughput of state-of-the-art OOD methods and $5.7\times$ that of HNSW, while maintaining comparable index size and comparable or lower indexing time.

\end{abstract}
\maketitle

\vldbtopmatter

\section{Introduction}

Vector similarity search, which calls to find the nearest neighbors of a query vector~$q$ in a large collection of base vectors~$\mathcal{D}$, now plays a core role in information retrieval~\cite{dpr, UniERF}, recommendation~\cite{MTMH, youtube}, and retrieval-augmented generation~\cite{rag, rag-survey}. As vector dimensionality and data scale grow, exact nearest-neighbor search becomes computationally expensive. Approximate nearest-neighbor search (ANNS) methods trade some accuracy for lower latency. Graph indexes, e.g., HNSW~\cite{hnsw}, which represent base vectors as vertices and their proximity relationships as edges, are widely used to efficiently navigate among high-dimensional vectors~\cite{hnsw, nsg, vamana} in ANNS.

Still, the effectiveness of graph indexes depends on how well the graph structure matches the queries it serves. When query vectors follow a distribution different from that of the base vectors, the performance of graph indexes degrades. This \emph{out-of-distribution} (OOD) query challenge arises commonly in multimodal retrieval; multimodal embedding models~\cite{mm-embed, VLM2Vec}, such as CLIP~\cite{clip}, map text, images, and other modalities into embeddings, to enable text queries that retrieve images or videos via vector similarity. Nevertheless, the sharing of an embedding space does not necessarily lead to aligned distributions; differences in modality and embedding model may place queries and base vectors in different regions or induce different distributions, a phenomenon described as the \emph{modality gap}~\cite{mindthegap}. The true nearest neighbors of an OOD query may thus lie far therefrom and scattered across the graph~\cite{ooddiskann, roargraph}. A graph built solely from base vectors may connect poorly to these neighbors and thus incite long traversals that still miss those true neighbors, hampering both recall and efficiency~\cite{ooddiskann, roargraph}. We refer to this challenge as OOD ANNS.

\begin{figure}[!t]
\vspace{1mm}
\centering
\captionsetup{skip=1pt}
\includegraphics[width=0.7\linewidth]{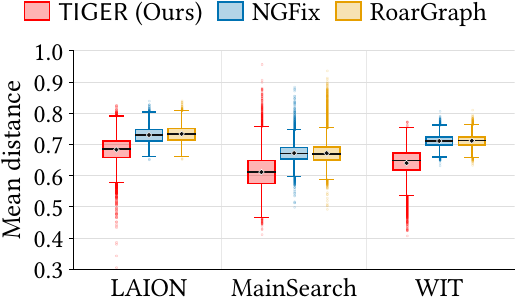}
\vspace{2mm}
\caption{Boxplot distributions of per-query mean evaluated distances by method and dataset (Recall@100 = 0.90).}\label{fig:meandis}
\vspace{-2mm}
\end{figure}

Recent works have addressed OOD ANNS by enhancing the graph index~$G$ with information from historical query workloads with their exact nearest neighbors provided~\cite{ooddiskann, roargraph, ngfix}. 
RoarGraph derives additional base vector edges by projecting a query-base vector bipartite graph onto~$G$~\cite{roargraph}; NGFix proposes Escape Hardness to identify difficult connections in~$G$ among a query's nearest neighbors~\cite{ngfix}; and CDMG+ leverages cross-distribution monotonicity to construct navigable paths~\cite{cdmg}. They all establish that workload-aware graph design eases OOD ANNS. However, such methods guide graph construction via structural criteria but do not account for how queries traverse the graph. An added edge may thus be geometrically plausible yet hardly ever traversed, even while excessive additions incur construction and online search overhead~\cite{roargraph, ngfix, cdmg}. Besides, these studies focus on offline graph construction and refrain from adapting the online search procedure to the OOD setting, thus incurring redundant large-distance computations. As an illustration, Figure~\ref{fig:meandis} plots the boxplot distribution of the mean distance evaluated across OOD queries for NGFix~\cite{ngfix} and RoarGraph~\cite{roargraph} and \ours on three datasets (LAION, MainSearch, WIT). The plot reveals that state-of-the-art methods evaluate quite large distance values, which suggests that they explore vertices that are unlikely to be nearest neighbors.

In this paper, we present \ours, a method that leverages the observed search behavior of historical queries to enhance the graph index and guide online search for OOD queries. As Figure~\ref{fig:meandis} shows, \ours evaluates smaller distance values than others when processing OOD queries, indicating that it explores promising vertices closer to the query. Moreover, by virtue of its indexing and online search techniques, \ours requires fewer distance computations and achieves better accuracy and search efficiency than prior methods.

We observe that, even for OOD queries, some nearest neighbors are reachable with little traversal cost, while others are difficult to reach in the graph index and account for much of the search cost. Rather than guessing which edges will help, we propose a \textit{Traversal-Guided Connectivity Enhancement} technique that efficiently simulates graph exploration by replaying historical queries on the current graph with a deliberately small search width. We classify a query's nearest neighbors as \textit{tractable}, if reached by this replay search, or \textit{intractable}, if missed. We propose directed edges from tractable to intractable neighbors, processing the latter in order of increasing distance from the query so that newly connected neighbors help expose farther ones. As the replay of historical queries reveals which edges are traversed, we employ this information in a \textit{Utility-based Edge Selection} method that scores proposed edges by the frequency with which they are proposed and, once inserted, traversed in subsequent queries to discover nearest neighbors, and retain those of highest utility, constrained by a per-vertex edge budget. We process the query workload in batches so that later simulations benefit from earlier graph enhancements, ultimately producing the augmented graph for OOD ANNS.

State-of-the-art methods start their online search from index-provided entry points that are shared across queries. In contrast, we initialize a candidate set with the nearest base-vector neighbors to the~$m$ historical queries closest to the incoming query~$q$. With a small~$m$, this \textit{Query-Adaptive Search-State Initialization} adds little overhead using an auxiliary graph index over historical queries. Search thus commences near regions relevant to~$q$, rather than from a single fixed entry point. We also impose a \emph{distance cutoff}, as we only admit candidates within a query-adaptive distance threshold into the candidate set and result set. Further, the nearest neighbors of OOD queries usually lie farther from the query and within a narrower distance range than those of in-distribution (ID) queries, making them harder to distinguish from non-neighbors. As a result, the search process may admit more non-neighbors into the result set and continue longer, even when the top-$K$ results no longer improve. To attenuate this effect, we apply a \textit{Progress-Based Stopping Rule} that terminates search when neither the top-$K$ results improve nor closer candidates are found over a configurable window of iterations.

Through extensive experiments on large real-world datasets, we show that \ours improves OOD ANNS efficiency and accuracy. On the WebVid dataset with Recall@100~$=0.95$, \ours achieves~$1.5$--$2.3$ times the QPS of the strongest OOD methods (i.e., NGFix, RoarGraph, CDMG+), and~$5.7\times$ the QPS of HNSW, while maintaining comparable index size and comparable or lower construction time. On ID queries, \ours also outperforms NGFix, RoarGraph, CDMG+, and HNSW, demonstrating its effectiveness for both OOD and ID ANNS. Our contributions are thus summarized as follows:
\vspace{-\topsep}
\begin{itemize}[leftmargin=*]
    \item A principled approach to OOD ANNS that exploits the observed historical-query search behavior for offline graph construction and online search.
    \item A traversal-guided graph augmentation method that identifies tractable and intractable nearest neighbors, and a utility-based method for selecting edges to add.
    \item A query-adaptive search-state initialization using nearby historical queries, along with a distance cutoff and progress-based termination in online search.
    \item Extensive experiments demonstrating the efficiency and effectiveness of \ours.
\end{itemize}

\section{Preliminaries}\label{sec:preliminary}

\subsection{Out-of-Distribution ANNS}\label{sec:prelim-vss}

\stitle{Approximate Nearest Neighbor Search (ANNS)} Given a database of~$N$ vectors in $d$-dimensional space~$\mathbb{R}^d$, $\mathcal{D} = \{ x_1, \ldots, x_N \}$, Nearest Neighbor Search (NNS) seeks the top-$K$ vectors closest to a query vector~$q$ by a distance function~$\delta(\cdot, \cdot)$, e.g., Euclidean distance, inner product, or cosine distance~\cite{roargraph, anns}. Let~$\operatorname{NN}_K(q)$ denote the exact top-$K$ nearest neighbors of~$q$. Finding the
exact top-$K$ nearest neighbors may require computing the distances between $q$ and all $N$ base vectors, which is costly for large-scale databases with large $N$ and high dimension $d$. To reduce the computation cost, Approximate Nearest Neighbor Search (ANNS) is adopted to return a set of~$K$ \emph{approximate} nearest neighbors~$\operatorname{ANN}_K(q)$, while maintaining high recall, measured as~$\mathrm{Recall@}K(q) =
\frac{ |\operatorname{ANN} _ K(q) \cap \operatorname{NN}_K(q)|} {K}$.

\stitle{Out-of-Distribution (OOD) ANNS} When the query vector~$q$ follows the same distribution as the base vectors in~$\mathcal{D}$, we consider~$q$ an in-distribution (ID) query. Still, in many cases, $q$ may follow a different embedding model or data modality than base vectors (e.g.,~text vs.~image), hence follow a different distribution from base vectors; then we consider~$q$ an out-of-distribution (OOD) query. Prior work~\cite{roargraph, ooddiskann} has attested a distribution gap between OOD queries and base vectors in embedding space, measured by the \emph{Wasserstein distance}~\cite{Vaserstein1969Markov, villani2009optimal} between distributions and the \emph{Mahalanobis distance}~\cite{mahalanobis1936} of individual vectors relative to the mean and covariance of~$\mathcal{D}$. By experiments, we find that the Wasserstein distance between an OOD query distribution and the base-vector distribution is ~$2.28$ times the in-distribution reference distance computed between two randomly sampled, non-overlapping subsets of base vectors from~$\mathcal{D}$ on WebVid~\cite{webvid} and 1.28 times on T2I~\cite{t2i}. Likewise, we find the average Mahalanobis distance of OOD queries relative to the base data to be~$2.1$--$4.5\times$ larger than that of the in-distribution reference across our evaluated datasets. In effect, OOD ANNS is more challenging than ID ANNS as OOD queries may be far from the base vectors and their true~$K$ nearest neighbors~$\operatorname{NN}_K(q)$ may be dispersed across the embedding space~\cite{roargraph, ooddiskann}. Indexes constructed from base vectors are prone to yielding lower result quality and incur higher query-processing costs on OOD queries. For example, on WebVid, HNSW achieves a~$\mathrm{Recall@100}$ of~$0.981$ at~$1341.9$ queries per second (QPS) on in-distribution queries with a search width of~$\ef = 120$. On the same index, OOD queries achieve a recall of only~$0.692$ with~$\ef = 120$. Increasing the search width to~$\ef = 2000$ raises the OOD recall to~$0.9495$, but throughput falls to~$128.1$~QPS (Figure~\ref{fig:recallqps}), more than $10\times$ lower than for in-distribution queries, which achieve higher recall.

\stitle{Utilizing Historical Queries} As we review in more detail in Section~\ref{sec:relatedwork}, a common approach to mitigate the challenges of OOD ANNS draws a set of historical queries~$\mathcal{H}$ from a distribution similar to that of online OOD queries~\cite{ooddiskann, ngfix, roargraph}, precomputes the exact result set of top-$k$ nearest neighbors~$\operatorname{NN}_k(h)$ of each~$h \in \mathcal{H}$ in $\mathcal{D}$, and derives additional indexing information from these queries and their precomputed neighbors to bridge the distribution gap. Our method \ours also utilizes a set of historical queries~$\mathcal{H}$ and their precomputed result sets~$\operatorname{NN}_k(h),\, h \!\in\! \mathcal{H}$ over base vectors~$\mathcal{D}$ to bridge the distribution gap between~$\mathcal{H}$ and~$\mathcal{D}$ and improve OOD search accuracy and efficiency. However, it differs from prior work in how it incorporates that information into the index and search process.

Table~\ref{tab:notations} presents the notations we employ.

\begin{table}[!t]
\centering
\caption{Frequently Used Notations}\label{tab:notations}
\vspace{-1mm}
\small
\resizebox{\linewidth}{!}{
        \begin{tabular}{ll}
        \toprule
        \textbf{Notation} & \textbf{Description} \\
        \midrule
        $\mathcal{D}, N, d$ & Base vector set in $\mathbb{R}^d$, size $N$, and dimension $d$ \\
        $\mathcal{H}$ & Historical query set in $\mathbb{R}^d$ \\
        $q, h$ & Online query $q \in \mathbb{R}^d$ and historical query $h \in \mathcal{H}$ \\
        $\delta(\cdot, \cdot)$ & Distance function (e.g., Euclidean, inner product, cosine) \\
        $K, k$ & Result size for $q$ and ground-truth list size for $h$ \\
        $\operatorname{NN}_K(q), \operatorname{ANN}_K(q)$ & Exact and approximate top-$K$ nearest neighbors of $q$ \\
        $\operatorname{NN}_k(h)$ & Precomputed exact top-$k$ nearest neighbors of $h$ \\
        $G_0, G^+, G_{\mathcal{H}}$ & Base graph, augmented graph, and historical query index \\
        $E, E^+, E_{\mathrm{cand}}$ & Original edges, added edges, and batch candidate edges \\
        $M, M_{\mathrm{add}}$ & Base graph max out-degree and max added out-degree \\
        $ef, ef_{\mathrm{con}}, ef_{\mathrm{sim}}$ & Beam search width for search, construction, and simulation \\
        $\mathcal{C}, \mathcal{R}, ep$ & Candidate set, result set, and entry point in beam search \\
        $\mathcal{V}_h, \mathcal{U}_h$ & Tractable and intractable nearest neighbors of $h$ \\
        $p(u, x), g(u, x), s(u, x)$ & Proposal count, traversal count, and utility score of $\langle u, x \rangle$ \\
        $\mathcal{S}(q), m$ & Retrieved top-$m$ closest historical queries to $q$ and count $m$ \\
        $\mathcal{P}(q), \mathcal{P}_\ell(q), \ell$ & Candidate seed pool, selected initial seed set, and its size \\
        $W, c$ & Stagnation window size and no-progress iteration counter \\
        $ \rho_q, \beta, \eta$ & Distance cutoff, seed scale, and stopping ratio \\
        \bottomrule
\end{tabular}}
\vspace{-2mm}
\end{table}

\subsection{Graph Index and Search}\label{sec:prelim-graph}

Graph indexes are widely used to organize the base vectors in ANNS into \emph{proximity graphs}~\cite{nsg, vamana, hnsw}. A graph index is a directed graph~$G = (V, E)$, where each vertex~$v \in V$ represents a base vector in~$\mathcal{D}$ and each directed edge~$\langle u, v \rangle \in E$ represents a proximity relationship between vertices~$u$ and~$v$, while a maximum out-degree~$M$ delimits the set of outgoing edges~$E(u)$ from each vertex~$u$.

Given a graph index~$G = (V, E)$, a query vector~$q$, and a beam search width~$\ef$ (the capacity of the result set~$\mathcal{R}$ in Algorithm~\ref{alg:prelim-beam-search}), the search starts from an entry point~$\ep \in V$ and initializes the candidate set~$\mathcal{C}$ and the result set~$\mathcal{R}$ to~$\{ \ep \}$ (Lines~1--2). While~$\mathcal{C}$ is not empty, the search iteratively selects the candidate~$u \in \mathcal{C}$ closest to~$q$ (Line~4). If~$|\mathcal{R}| \ge \ef$ and~$\delta(q, u)$ exceeds the maximum distance~$\max_{x\in\mathcal R}\delta(q,x)$, the search terminates (Line~5). Otherwise, for each unvisited out-neighbor~$v$ of~$u$, we compute~$\delta(q, v)$ and mark~$v$ as visited (Lines~6--7). If~$|\mathcal{R}| < \ef$ or~$\delta(q, v) < \max_{x\in\mathcal R}\delta(q,x)$, we add~$v$ to~$\mathcal{C}$ and~$\mathcal{R}$ (Lines~8--9), while we cap~$|\mathcal{R}|$ at~$\ef$ by removing the vector farthest from~$q$ as necessary (Lines~10--11). Upon termination, we return the top-$K$ vectors in~$\mathcal{R}$ closest to~$q$ as~$\operatorname{ANN}_K(q)$.

The construction of a graph index starts with an empty graph and incrementally inserts base vectors. For each new vector~$u$, we employ the search algorithm above to identify candidate neighbors in the existing graph, and add edges from~$u$ to selected candidates according to index-specific rules. For instance, HNSW~\cite{hnsw} applies a pruning heuristic that connects~$u$ to a candidate~$v$ only if~$v$ is closer to~$u$ than to any already selected neighbor of~$u$.

\begin{algorithm}[!t]
\algrenewcommand{\algorithmicrequire}{\textbf{Input:}}
\algrenewcommand{\algorithmicensure}{\textbf{Output:}}
  \caption{Beam Search}
  \label{alg:prelim-beam-search}
  \begin{algorithmic}[1]
  \small
    \Require Graph $G=(V,E)$, query $q$, $K$, entry point $ep$, search width $ef$
    \State Compute $\delta(q,ep)$ and mark $ep$ as visited
    \State Candidate set $\mathcal C\gets \{ep\}$; Result set $\mathcal R\gets \{ep\}$
    \While{$\mathcal C\ne\varnothing$}
      \State $u\gets$ pop the vector from $\mathcal C$ with {\em minimum} $\delta(q,u)$   
      \State \textbf{if} $|\mathcal R|\geq ef$ and $\delta(q,u)>\max_{x\in\mathcal R}\delta(q,x)$
             \textbf{then break}
      \For{each \textit{unvisited} out-neighbor $v$ of $u$}
        \State Compute $\delta(q,v)$ and mark $v$ as visited  
        \If{$|\mathcal R|<ef$ or $\delta(q,v)<\max_{x\in\mathcal R}\delta(q,x)$}
          \State 
                 $\mathcal R\gets\mathcal R\cup\{v\}$; $\mathcal C\gets\mathcal C\cup\{v\}$
                 \While{$|\mathcal R|>ef$} 
                    \State remove the element with the largest $\delta(q,x)$ from $\mathcal R$ 
                  \EndWhile
        \EndIf
      \EndFor
    \EndWhile
    \State \Return the top-$K$ vectors in $\mathcal R$ 
  \end{algorithmic}
\end{algorithm}

Vanilla graph indexes are built solely on information from base data~$\mathcal{D}$ and are therefore vulnerable to performance degradation on OOD queries. As Figure~\ref{fig:stagnation} testifies, the nearest neighbors to an OOD query~$q$ are often farther from~$q$ than those of ID queries. In consequence, the connectivity among an OOD query's nearest neighbors is weaker, hindering the beam search capacity to traverse from one neighbor to another. Besides, as these neighbors are less distinguishable from other base vectors by distance, beam search may admit more non-nearest-neighbors into~$\mathcal{R}$ and require more iterations to satisfy the stopping condition (Line 5, Algorithm~\ref{alg:prelim-beam-search}).

\section{Related Work}\label{sec:relatedwork}

\stitle{ANNS} Current ANNS methods are broadly divided into hash-based~\cite{lsh, qalsh, optimalhash}, quantization-based~\cite{sift, rabitq, ex-rabitq}, and graph-based methods~\cite{nsw, hnsw, nsg, tau-mng, vamana, vsag}. Hash-based methods map nearby vectors to the same bucket with higher probability than distant ones; while some provide theoretical guarantees, high recall requires additional hash tables or extensive probing. Quantization-based methods encode vectors compactly to accelerate approximate distance computations and thus reduce memory and bandwidth costs at scale. Graph indexes represent vectors as vertices and connect them via edges to guide search. They perform well in practice and can be combined with other methods~\cite{symphonyqg, survey1}. Representative proximity graph indexes include NSW~\cite{nsw}, which incrementally connects each inserted vector to nearby ones, forming short- and long-range links, and HNSW~\cite{hnsw}, which organizes such graphs hierarchically. NSG~\cite{nsg} selects edges to monotonically search a single-layer graph, while $\tau$-MNG~\cite{tau-mng} relaxes the edge occlusion rule with a threshold $\tau$ to enforce local $\tau$-monotonicity. Vamana~\cite{vamana} selects a bounded number of edges to balance connectivity and diversity.

\stitle{OOD ANNS} The performance of the graph indexes degrades significantly on OOD ANNS, where queries and base vectors follow different distributions (Section~\ref{sec:preliminary}). Several OOD graph indexes have been proposed to ameliorate this degradation, leveraging historical queries to enhance the connectivity of the graph index and improve OOD search performance. RoarGraph~\cite{roargraph} builds a bipartite graph between base vectors and historical queries, projects each query to its nearest base vector, avoiding the addition of query nodes into the graph, and improves connectivity by assigning additional neighbors to base vectors. NGFix~\cite{ngfix} introduces Escape Hardness (EH) to measure the difficulty of reaching one of a query's precomputed nearest neighbors from another. EH is the minimum of the maxima nearest-neighbor ranks encountered along all paths between the two nodes; a higher EH value indicates a more difficult connection for greedy search. Computing EH for a query takes~$O(N_q^3)$ time, where~$N_q$ is the number of nearest neighbors considered for query~$q$. NGFix considers candidate edges in increasing order of inter-node distance, and adds edges between node pairs whose EH exceeds a prescribed threshold. CDMG+~\cite{cdmg} introduces cross-distribution monotonicity to provide a theoretical foundation for graph navigation under distribution mismatch, and constructs a graph index that guarantees monotonic OOD search paths. RobustVamana~\cite{ooddiskann} adds OOD query vectors as navigators on disk-resident indexes and connects them to base vectors to partially recover accuracy.

Nevertheless, all these methods guide graph construction by criteria defined on the graph structure itself, overlooking how the search process operates. Moreover, they focus on offline index construction and do not propose how to guide online OOD search. Contrariwise, \ours uses observed historical-query search behavior to enhance both offline graph construction and online search.

\begin{figure}[!t]
\centering
\captionsetup{skip=1pt}
\includegraphics[width=1\linewidth]{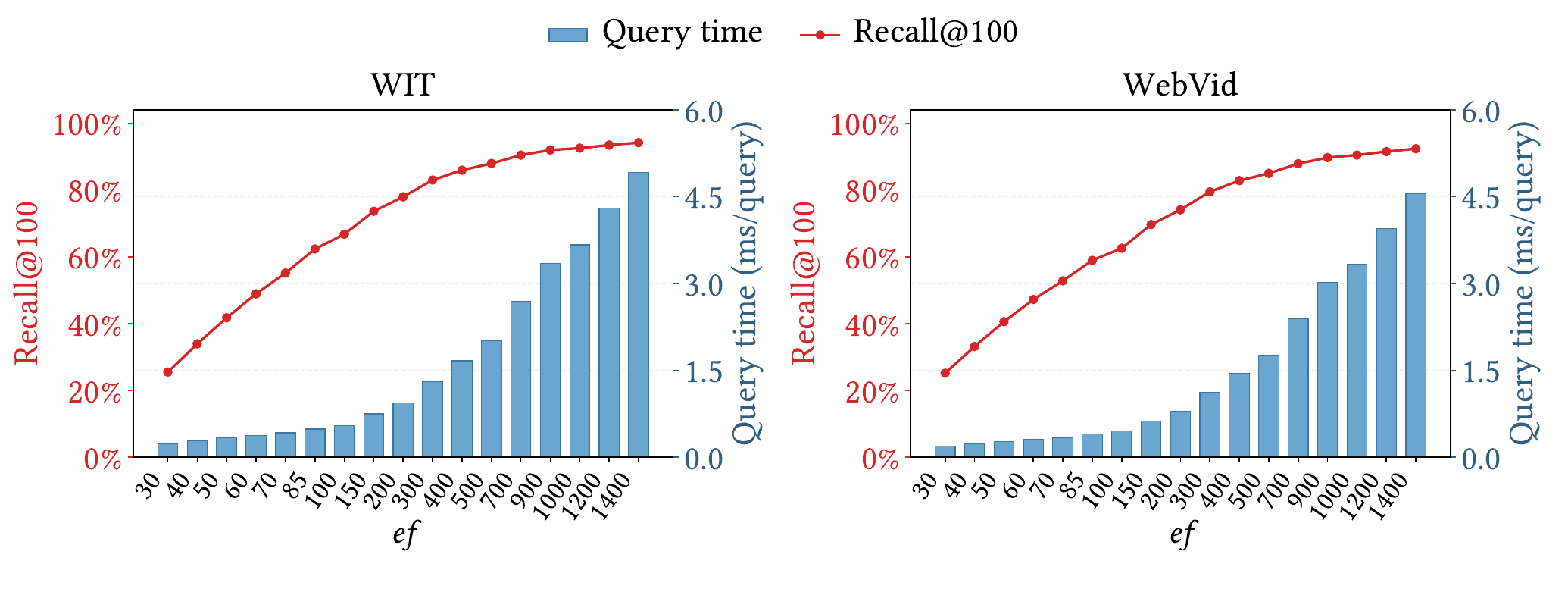}
\vspace{-5mm}
\caption{Recall and query time vs \ef for OOD queries.}\label{fig:eftime}
\vspace{-2mm}
\end{figure}

\stitle{Other ANNS Variants} ANNS research also addresses query constraints and hardware-specific execution. \emph{Filtered} ANNS~\cite{filtered-diskann, acorn, serf} returns results that satisfy attribute predicates. Adaptive search and early termination~\cite{learnedet, darth, patience2025} adjust the search effort, e.g., terminating once they reach a target recall or quality criterion. Disk-based ANNS~\cite{vamana, ooddiskann} supports indexes whose data resides partly or entirely on disk storage, where I/O is the key concern. GPU-based ANNS~\cite{faiss, cagra, tagore} adapts index construction and search to GPU memory and parallel-processing constraints.

\section{Indexing}\label{sec:indexing}

As discussed above, the nearest neighbors of an OOD query are typically dispersed in the embedding space, hampering the navigation among them on a regular graph index. OOD ANNS may therefore have to traverse several intermediate vectors to reach the true nearest neighbors and even fail to discover some of them, incurring high cost and low quality. Mainstream approaches leverage the exact nearest neighbors to historical queries to improve graph connectivity and hence OOD-query navigation~\cite{ooddiskann}. However, current methods add edges under fixed structure-based criteria that do not necessarily reflect how OOD queries traverse the graph (Section~\ref{sec:relatedwork}).

To mitigate this deficiency on OOD-query navigation, \ours replays the historical-query search process on the graph, uses the outcomes to determine which of the precomputed historical-query nearest neighbors are easily reachable (\textit{tractable}) and which are not (\textit{intractable}), and strengthens connectivity from the former to the latter based on measured {\em edge utility}.

\subsection{Traversal-Guided Connectivity Enhancement}\label{sec:simulation}

Figure~\ref{fig:eftime} reveals that increasing the search width $\ef$ improves recall for OOD queries, but also increases query time, on WIT and WebVid datasets. Notably, the recall gain and query-time cost are \emph{nonlinear} in~\ef. Increasing a smaller~\ef from~30 to~70 significantly enhances recall while only slightly burdening query time. Contrarily, increasing a larger~\ef from~200 to~1400 incurs a sharp query time overhead with a modest recall gain. Further, a small~\ef utilizes the graph index to find some nearest neighbors at low traversal cost, while finding the remaining neighbors may require traversing several intermediate vectors and thus incur high computational cost. In that sense, some OOD-query nearest neighbors are \emph{tractable}, i.e., identified with a small~\ef, while others are \emph{intractable}, i.e., missed by a small-\ef search and calling for more traversal effort.

To enhance graph connectivity, we observe historical queries as they search the current graph, identify their tractable nearest neighbors, and add edges from such neighbors to intractable ones to render them reachable without traversing intermediate vectors. We surmise that such edges, added via simulated traversal feedback, benefit future queries from the same distribution. Starting with a base graph~$G$, we partition the historical queries into batches. For each batch, we beam-search the current graph index by Algorithm~\ref{alg:prelim-beam-search} for each query to identify its tractable and intractable nearest neighbors. We then enhance the connectivity from tractable to intractable nearest neighbors, as explained in the following and in Section~\ref{sec:edge-selection}, to produce an enhanced graph index for the next batch. Processing all batches leads to the final augmented graph ~$G^+$.

\stitle{Bridging Tractable and Intractable Nearest Neighbors} When simulating traversals to establish tractability for index augmentation purposes, we use a small search width~$\ef_{\mathrm{sim}}$ (e.g.,~$50$), which suffices to identify tractable nearest neighbors with recall about~$41\%$ and at low time cost (e.g.,~0.3 ms), as Figure~\ref{fig:eftime} shows. Let~$\mathcal{V}_h$ denote the set of tractable nearest neighbors of a historical query~$h$, consisting of the vectors in $\operatorname{NN}_k(h)$ admitted into the result set $\mathcal{R}$ during the search for $h$ with $\ef_{\mathrm{sim}}$. We denote the remaining, intractable nearest neighbors of~$h$, that are not found under $\ef_{\mathrm{sim}}$, as~$\mathcal{U}_h = \operatorname{NN}_k(h) \setminus \mathcal{V}_h$.

If we were to add edges from each tractable neighbor to each intractable neighbor, we would introduce~$|\mathcal{V}_h||\mathcal{U}_h|$ connecting edges for each historical query~$h$. Such exhaustiveness is however unnecessary. We only need to add at most one incoming edge to each intractable nearest neighbor~$x \in \mathcal{U}_h$, outgoing from a tractable nearest neighbor~$u \in \mathcal{V}_h$. Intuitively, as~$u$ is easily reachable from the entry point, connecting~$u$ to~$x$ forms a directed path from the entry point to~$x$ and thus renders~$x$ easily reachable as well, improving the graph index connectivity.

To propose connecting edges, we process intractable nearest neighbors in increasing order of distance from the historical query~$h$. Let~$E_h$ denote the set of proposed connecting edges for~$h$, where initially~$E_h = \varnothing$. For each intractable nearest neighbor~$x$, we find its nearest neighbor~$u \in \mathcal{V}_h$, and add the proposed directed edge~$\langle u, x\rangle$ to~$E_h$. Since~$u$ is tractable, the proposed edge allows~$x$ to be reached in one additional step; thus, we now regard~$x$ as tractable and include it in~$\mathcal{V}_h$, i.e.,~$\mathcal{V}_h\gets \mathcal{V}_h \cup \{x\}$, so that~$x$ may serve as a source for subsequent connections to intractable nearest neighbors. Thereby, we propose at most~$|\mathcal{U}_h|$ edges for each historical query~$h$, one for each vector in~$\mathcal{U}_h$. Example~\ref{example:addedge} illustrates the process.

\begin{figure}[!t]
\vspace{-2mm}
\centering\captionsetup{skip=1pt}
\includegraphics[width=0.7\linewidth]{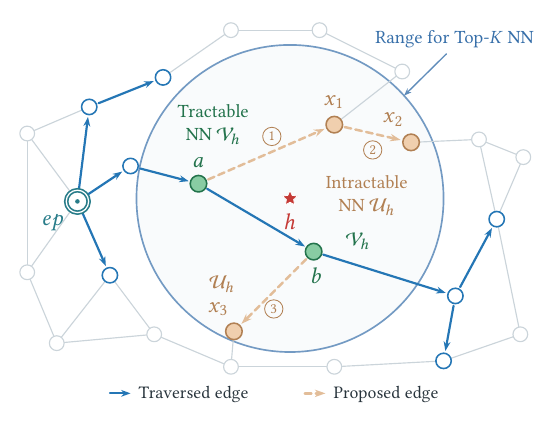}
\caption{Example of proposing edges from tractable to intractable nearest neighbors for query $h$.}\label{fig:tga}
\vspace{-2mm}
\end{figure}

\begin{example}\label{example:addedge}
Figure~\ref{fig:tga} illustrates a historical query $h$ whose ground-truth nearest neighbors are $\operatorname{NN}_k(h) = \{a, b, x_1, x_2, x_3\}$. Searching the graph from its entry point for $h$ with a small search width~$\ef_{\mathrm{sim}}$ results in the tractable nearest neighbors (green) $\mathcal{V}_h = \{a, b\}$. The remaining nearest neighbors, $\mathcal{U}_h = \{x_1, x_2, x_3\}$, are intractable (orange). 
Since~$\delta(h,x_1) < \delta(h,x_2) < \delta(h,x_3)$, we process intractable nearest neighbors in this order. As~$a$ is the nearest member of $\mathcal{V}_h$ to~$x_1$, we propose the edge~$\langle a, x_1 \rangle$ and add it to~$E_h$, rendering~$x_1$ easily reachable from~\ep, hence we treat~$x_1$ as tractable and update~$\mathcal{V}_h\gets \mathcal{V}_h \cup \{x_1\} = \{a, b, x_1\}$ and remove~$x_1$ from $\mathcal{U}_h$. Next,~$x_1$ is the nearest member of~$\mathcal{V}_h=\{a, b, x_1\}$ to~$x_2$, so we propose the edge~$\langle x_1, x_2 \rangle$, add it to~$E_h$, and update~$\mathcal{V}_h\gets \mathcal{V}_h \cup \{x_2\}{=}\{a, b, x_1, x_2\}$. Lastly, $b$ is the nearest member of~$\mathcal{V}_h = \{a, b, x_1, x_2\}$ to~$x_3$, hence we propose the edge~$\langle b, x_3 \rangle$ and add it to~$E_h$. Thus, $E_h = \{ \langle a, x_1 \rangle, \langle x_1, x_2 \rangle, \langle b, x_3 \rangle\}$ renders all nearest neighbors of~$h$ easy to find.

\end{example}

Crucially, the edges in~$E_h$ are not added to the graph index immediately after they are proposed. They may be discarded due to the maximum number of edges allowed to add for each vector or due to the edge selection process we describe in Section~\ref{sec:edge-selection}.

Moreover, processing the intractable nearest neighbors in order of increasing distance from the historical query~$h$ ensures that each new edge to an intractable nearest neighbor $x \in \mathcal U_h$ originates from either a tractable nearest neighbor or an intractable nearest neighbor closer to $h$ than $x$. Therefore, reaching $x$ via newly added edges will never require visiting another intractable nearest neighbor farther from $h$ than $x$. 
For example, let~$u \in \mathcal{V}_h$ and~$x_1, x_2 \in \mathcal{U}_h$ satisfy~$\delta(h,x_1) < \delta(h,x_2)$. If~$x_2$ were processed before~$x_1$, then the proposed edges might form a path~$u \to x_2 \to x_1$. For a future query~$q$ similar to~$h$, $x_1$ is likely to be closer to~$q$ than~$x_2$. Beam search would then be likely to reject~$x_2$ or terminate before scanning it, preventing the search from reaching~$x_1$ via this path. Processing intractable nearest neighbors in order of increasing distance from~$h$ alleviates this risk. If a historical query~$h$ has no tractable nearest neighbors (i.e.,~$\mathcal{V}_h = \varnothing$), we initialize~$\mathcal{V}_h$ with its nearest neighbor and treat the remaining nearest neighbors as intractable. 

\begin{algorithm}[!t]
  \algrenewcommand{\algorithmicrequire}{\textbf{Input:}}
  \algrenewcommand{\algorithmicensure}{\textbf{Output:}}
  \caption{\ours Indexing Algorithm}
  \label{alg:tga}
  \small
  \begin{algorithmic}[1]
    \Require Base graph $G_0$=$G$=$(V, E)$, historical batches $\{\mathcal{H}_1, \dots, \mathcal{H}_B\}$,  $\operatorname{NN}_k(h)$ for $h$, entry point $ep$, search width $ef_{\mathrm{sim}}$, limit $M_{\mathrm{add}}$
    \Ensure Augmented graph $G^+=(V, E\cup E^+)$
    \State Added Edges $E^+ \gets \varnothing$
    \For{$b = 1$ \textbf{to} $B$}
      \ForAll{$h \in \mathcal{H}_b$ \textbf{in parallel}}   
        \State On the current graph index $G_{b-1}$,   search with $ef_{\mathrm{sim}}$ for $h$
        \State Same as Lines~1--7 in Algorithm~\ref{alg:prelim-beam-search} to visit each unvisited out-neighbor $v$ of the closest candidate $u \in \mathcal{C}$
        \If{$\langle u, v\rangle \in E^+$ \textbf{and} $v \in \operatorname{NN}_k(h)$ }
        \State $g(u, v) \gets g(u, v) + 1$
        \EndIf
        \State Same as Lines~8--11 in Algorithm~\ref{alg:prelim-beam-search} to update $\mathcal{C}$ and $\mathcal{R}$
        \State $\mathcal{V}_h {\leftarrow} \{v \in \operatorname{NN}_k(h) \mid v \text{ was admitted into } \mathcal{R}\}$
        \State $\mathcal{U}_h {\leftarrow} \operatorname{NN}_k(h) \setminus \mathcal{V}_h$;\; $E_h \leftarrow \varnothing$
        \If{$\mathcal{V}_h = \varnothing$} 
        \State $x_1 \gets \arg\min_{x \in \mathcal{U}_h} \delta(h, x)$; $\mathcal{V}_h \gets \{x_1\}$; $\mathcal{U}_h \gets \mathcal{U}_h \setminus \{x_1\}$
        \EndIf
        \ForAll{$x \in \mathcal{U}_h$ in increasing order of $\delta(h, x)$}
          \State $u \gets \arg\min_{v \in \mathcal{V}_h} \delta(v, x)$
          \If{$\langle u, x\rangle \notin G_{b-1}$}
          \State $E_h \gets E_h \cup \{\langle u, x\rangle\}$ \State $p(u, x) \gets p(u, x) + 1$
          \EndIf
          \State $\mathcal{V}_h \gets \mathcal{V}_h \cup \{x\}$
        \EndFor
      \EndFor
      \State $E_{\mathrm{cand}} \gets \bigcup_{h \in \mathcal{H}_b} E_h$
      \State Update utility score $s(u, x) \gets p(u, x) + g(u, x)$ for all $\langle u, x\rangle \in E^+ \cup E_{\mathrm{cand}}$ 
      \ForAll{$\langle u, x\rangle \in E_{\mathrm{cand}}$}
        \If{$|E^+(u)| < M_{\mathrm{add}}$} 
        \State $E^+ \gets E^+ \cup \{\langle u, x\rangle\}$; record batch number $b$ for $\langle u, x\rangle$
        \Else 
            \State Get the least utility edge $e_{\min} \in \arg\min_{e \in E^+(u)} s(e)$ that is inserted earliest 
            \If{$s(u, x) > s(e_{\min})$ \textbf{or} $\bigl(s(u, x) = s(e_{\min})$ and $e_{\min}$ was inserted before batch $b\bigr)$}
              \State $E^+{\gets} \bigl(E^+ \setminus \{e_{\min}\}\bigr) \cup \{\langle u, x\rangle\}$; record batch number $b$
            \EndIf
        \EndIf
      \EndFor
      \State $G_b \gets (V, E \cup E^+)$
    \EndFor
    \State \textbf{return} $G^+ = G_B$
  \end{algorithmic}
\end{algorithm}

\stitle{Batched Connectivity Enhancement} As processing historical queries sequentially to augment edges would be inefficient, we partition~$\mathcal{H}$ in its given order into fixed-size batches $\mathcal{H}_1, \dots, \mathcal{H}_B$. Algorithm~\ref{alg:tga} starts with an initial graph index~$G_0=G$ built from base vectors. Let $E^+$ denote the set of edges added into the graph index for enhancing connectivity (Line 1). For each batch $\mathcal{H}_b$, we apply the above process to propose edges~$E_h$ for each historical query $h\in\mathcal{H}_b$, using the current graph index $G_{b-1}$, which is the index augmented after processing the previous $b-1$ batches (Lines~2--18). Thus, each batch benefits from edges added by earlier batches, which improve graph connectivity and may reduce the number of intractable nearest neighbors for queries in the current batch.

Specifically, we search~$G_{b-1}$ to obtain the tractable and intractable nearest neighbors for all historical queries in~$\mathcal{H}_b$ in parallel (Lines~2--12). Note that Lines~6--7 will be explained in Section~\ref{sec:edge-selection}. We then propose edges connecting~$\mathcal{V}_h$ and~$\mathcal{U}_h$ to form~$E_h$ for each~$h \in \mathcal{H}_b$ (Lines~13--18). For each intractable nearest neighbor~$x \in \mathcal{U}_h$, processed in order of increasing distance from~$h$, we find its nearest neighbor~$u$ in~$\mathcal{V}_h$ (Line~14). If edge~$\langle u, x\rangle$ does not exist in~$G_{b-1}$, we add it to~$E_h$ (Lines~15--16). Line~17 is used in Section~\ref{sec:edge-selection}. We then update~$\mathcal{V}_h$ to include~$x$ (Line~18). Taking the union of the proposed edge sets~$E_h$ for all queries in~$\mathcal{H}_b$ yields the set~$E_{\mathrm{cand}}$ of candidate edges proposed for addition to the graph (Line~19).

Not all proposed edges in $E_{\mathrm{cand}}$ are necessarily added to the graph index. During the batch processing, some promising vectors that are tractable for many historical queries may receive many proposed outgoing edges to intractable nearest neighbors. Such edges may lead to exceptionally high out-degree and, consequently, large index size and search cost when online search encounters these vectors and scans their out-neighbors. To avoid this issue, we limit the number of additional outgoing edges for each base vector in the augmented graph index. In addition to the original outgoing edges of each base vector in~$G_0$, we allow at most~$M_\mathrm{add}$ additional outgoing edges per base vector across the entire connectivity enhancement process. Section~\ref{sec:edge-selection} describes how we select the most promising edges from~$E_{\mathrm{cand}}$ for addition to the augmented graph index $G^+$.
\subsection{Utility-Based Edge Selection}\label{sec:edge-selection}

As recounted in Section~\ref{sec:simulation}, $E_{\mathrm{cand}}$ contains the candidate edges proposed based on the simulation results for the $b$-th batch on the current graph~$G_{b-1}$. Let~$E_{\mathrm{cand}}(u) \subseteq E_{\mathrm{cand}}$ denote the set of candidate edges that start from node~$u$ and~$E^+(u)$ denote the set of out-edges of~$u$ inserted in previous batches. Adding all edges in~$E_{\mathrm{cand}}(u)$ to~$G_{b-1}$ (i.e., to~$E^+(u)$) may result in an updated $E^+(u)$ whose size overflows the degree budget~$M_{\mathrm{add}}$. As mentioned, such overflow can happen if~$u$ is a tractable nearest neighbor for many historical queries, each proposing edges from~$u$ to its intractable nearest neighbors. We therefore need to select which edges in~$E_{\mathrm{cand}}(u)$ and~$E^+(u)$ to retain and which to prune, ensuring that the number of added out-edges of~$u$ in the updated graph~$G_b$ does not exceed~$M_{\mathrm{add}}$ after processing the batches.

We propose a utility-based edge selection method to select the most useful edges from $E_{\mathrm{cand}}(u)$ and $E^+(u)$ for each base vector~$u$. We consider two aspects of edge utility: (1)~how many historical queries propose the edge, and (2)~how many historical queries traverse the edge to discover a nearest neighbor after it is inserted into the graph index.

Specifically, a candidate edge~$\langle u, x\rangle$ may be proposed by multiple historical queries, each of which has~$u$ as a tractable nearest neighbor and $x$ as an intractable nearest neighbor. Intuitively, an edge proposed by more historical queries is more likely to be useful. After an edge~$\langle u, x\rangle$ is inserted into the graph index, later historical queries in subsequent batches may traverse it. The number of such traversals also reflects the edge's usefulness.

Accordingly, we define two variables: $p(u,x)$ counts the historical queries proposing~$\langle u, x \rangle$ before its addition into graph index, and~$g(u,x)$ counts the historical queries traversing~$\langle u, x\rangle$ to discover~$x \in \operatorname{NN}_k(h)$ after its insertion.

While processing historical queries in Algorithm~\ref{alg:tga}, each time a historical query~$h$ proposes a candidate edge $\langle u, x\rangle$, we increase~$p(u,x)$ by one (Lines~15--17). The value of $p(u,x)$ is initialized to zero. When searching the graph index $G_{b-1}$ for a historical query~$h$ (Lines~4--8), each time the search examines an unvisited exact nearest neighbor~$v \in \operatorname{NN}_k(h)$ through an added edge~$\langle u, v\rangle \in E^+$, we increase~$g(u, v)$ by one (Line~7). The value of~$g(u,x)$ is initialized to zero when the edge is inserted for the first time and persists across batches. Note that~$p(u,x)$ and~$g(u,x)$ are maintained over edges in~$E_{\mathrm{cand}}$ and $E^+$. The edges in the initial graph index $G$ are not modified.

If, after the~$b$-th batch, the candidate edges~$E_{\mathrm{cand}}(u)$ and previously inserted edges~$E^+(u)$ put together exceed the degree budget~$M_{\mathrm{add}}$ for a node~$u$, we use~$p(u,x)$ and~$g(u,x)$ to evaluate each edge~$\langle u, x\rangle$ in~$E_{\mathrm{cand}}(u)\cup E^+(u)$ and preserve the~$M_{\mathrm{add}}$ edges of highest utility. Note that a candidate edge~$\langle u, x\rangle$ may be proposed in multiple batches before it is inserted into the graph index, with its proposal count~$p(u,x)$ accumulating across batches. After insertion, $p(u,x)$ no longer increases, while~$g(u,x)$ accumulates as later historical queries traverse the edge.

Together, $p(u,x)$ and~$g(u,x)$ provide a comprehensive measure of edge utility. An edge inserted in an early batch gets fewer opportunities to be proposed, and may therefore have a smaller~$p(u,x)$ than an edge inserted later. However, if it is useful, it has the opportunity to be traversed by subsequent queries and may therefore have a larger~$g(u,x)$. Conversely, an edge inserted later may obtain a larger~$p(u,x)$ because it had more opportunities to be proposed, but has fewer opportunities to be traversed by subsequent queries, resulting in a smaller~$g(u,x)$. We thus define the edge utility score~$s(u,x)$ as a combination of~$p(u,x)$ and~$g(u,x)$:
\begin{equation}\label{eq:edge-score-update} 
s(u, x) = p(u,x)+g(u,x).
\end{equation} 

Intuitively, edges that are frequently proposed before insertion or frequently traversed after insertion receive high utility scores. When the size of~$E_{\mathrm{cand}}(u) \cup E^+(u)$ exceeds the degree budget~$M_{\mathrm{add}}$, we preserve the~$M_{\mathrm{add}}$ edges with the highest utility scores~$s(u,x)$ and prune the rest. Note that edge utility scores~$s(u,x)$ are not reset even if an edge~$\langle u, x\rangle$ is removed from the graph during edge selection, as the same edge may be proposed again in later batches.

In Algorithm~\ref{alg:tga}, from Lines~20 to~28, we perform utility-based edge selection after searching each historical query in the $b$-th batch to obtain the candidate edges $E_{\mathrm{cand}}$. We first update the edge utility scores $s(u,x)$ for all edges in $E_{\mathrm{cand}}$ and $E^+$ by the latest $p(u,x)$ and $g(u,x)$ (Line~20). Then, as long as fewer than~$M_\text{add}$ out-edges from~$u$ have been added to~$E^+(u)$, we insert each considered candidate edge~$\langle u, x \rangle \in E_{\mathrm{cand}}$ into the graph index directly (Lines~21--23). Otherwise, we must decide which~$M_\text{add}$ edges to retain from~$E^+(u) \cup \{ \langle u, x \rangle\}$. To do so, we select the edge~$e_{\min}$ in~$E^+(u)$ with the lowest score; if multiple edges in~$E^+(u)$ are tied at the lowest score, we select one from the earliest insertion batch as least useful (Line~25); that is an edge that has undergone more simulation rounds to accumulate~$g(\cdot)$ and yet has achieved the same score as others, indicating lower utility per batch than more recently inserted edges; to facilitate tie-breaking, when inserting an edge into~$E^+$, we record its insertion batch~$b$ (Lines~23 and~27). Then, if~$s(u,x) > s(e_{\min})$ or~$s(u,x) = s(e_{\min})$ and~$e_{\min}$ has been inserted before batch~$b$, we replace~$e_{\min}$ with~$\langle u, x \rangle$ in the graph index (Lines~26--27). After processing all candidate edges, we obtain the updated graph index~$G_b$ and proceed to the next batch. After processing all batches, we obtain the final augmented graph index~$G^+ = G_B$ with edges~$E \cup E^+$, where~$E$ is the set of original edges in~$G_0$ and~$E^+$ is the set of added edges (Line~29).

\begin{figure}[!t]
    \centering\captionsetup{skip=1pt}
    \includegraphics[width=0.95\linewidth]{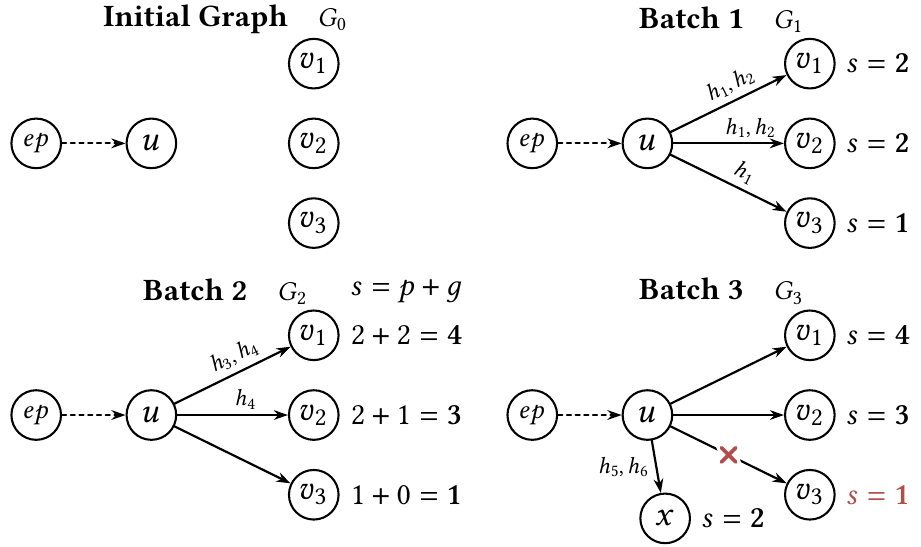}
    \caption{Example of utility-based edge selection from an initial graph through three batches.}
    \label{fig:feedback}
    \vspace{-4mm}
\end{figure}

\begin{example} 
Figure~\ref{fig:feedback} illustrates utility-based edge selection for a base vector $u$ over three batches, with $M_{\mathrm{add}}=3$. For clarity, the full graph index $G_0$ is omitted; only edges relevant to this example are shown.
Initially, $E^+(u)=\varnothing$.

In Batch~1, the historical queries are $\mathcal{H}_1=\{h_1,h_2\}$, which are processed by the traversal-guided connectivity enhancement in Section~\ref{sec:simulation}. Query $h_1$ proposes edges from its tractable nearest neighbor $u$ to its intractable nearest neighbors $v_1$, $v_2$, and $v_3$, while $h_2$ proposes edges from $u$ to $v_1$ and $v_2$. The three distinct edges are added to $E^+(u)$ because their number does not exceed the budget $M_{\mathrm{add}}=3$, yielding graph index $G_1$. The symbols above each edge in Figure~\ref{fig:feedback} identify the queries that propose each edge. Thus, $p(u,v_1)=p(u,v_2)=2$ and $p(u,v_3)=1$, and consequently, the utility scores are $s(u,v_1)=2$, $s(u,v_2)=2$, and $s(u,v_3)=1$.

In Batch~2, the historical queries are $\mathcal{H}_2=\{h_3,h_4\}$. During search on $G_1$, $h_3$ discovers its nearest neighbor $v_1$ by traversing $\langle u,v_1\rangle$, while $h_4$ discovers $v_1$ and $v_2$ by traversing $\langle u,v_1\rangle$ and $\langle u,v_2\rangle$, respectively. The symbols on each edge identify the queries that traverse it to discover a nearest neighbor. Thus, $g(u,v_1)=2$, $g(u,v_2)=1$, and $g(u,v_3)=0$. Since the proposal counts are unchanged, the updated utility scores are $s(u,v_1)=4$, $s(u,v_2)=3$, and $s(u,v_3)=1$.

In Batch~3, the historical queries are $\mathcal{H}_3=\{h_5,h_6\}$. Suppose both queries propose the new candidate edge $\langle u,x\rangle$, and no existing added edge is traversed. Then $p(u,x)=2$, $g(u,x)=0$, and $s(u,x)=2$. Since adding $\langle u,x\rangle$ would exceed $u$'s degree budget $M_{\mathrm{add}}$, we compare its score with the lowest score among the existing added edges. Because $s(u,x)=2>s(u,v_3)=1$, we replace $\langle u,v_3\rangle$ with $\langle u,x\rangle$ in $E^+(u)$, yielding $G_3$.
\end{example}

\stitle{Discussion on Dynamic Updates} Our indexing framework can naturally support dynamic updates. Given the current augmented graph index~$G^+$, when a new base vector~$v$ arrives, we insert it into the graph index using the standard graph-index construction procedure introduced in Section~\ref{sec:preliminary}. Similarly, when a base vector~$v$ is deleted, we remove it from the graph index and repair its neighborhood connections, as in standard graph indexes. Moreover, since historical queries are processed incrementally in batches, newly arriving historical queries can also be used to update the graph index and further enhance its connectivity.

\section{Online Search}\label{sec:method-online-search}

With the augmented graph index $G^+$, we develop the search algorithm for an OOD query $q$, as shown in Algorithm \ref{alg:online-search}. For query efficiency, in Section~\ref{sec:entry}
we develop a \emph{query-adaptive search-state initialization} technique that leverages historical queries to initialize the search state with high-quality base vectors (Lines~1--5). In Section~\ref{sec:stagnation-stop}, we also design search optimizations to reduce unnecessary exploration of the augmented graph by imposing a strict condition for admitting intermediate base vectors into the candidate and result sets and utilizing a progress-based early stopping technique (Lines~6--22). 

\begin{algorithm}[t]
  \algrenewcommand{\algorithmicrequire}{\textbf{Input:}}
  \algrenewcommand{\algorithmicensure}{\textbf{Output:}}
  \caption{\ours Online Search}
  \label{alg:online-search}
  \small
  \begin{algorithmic}[1]
    \Require Augmented graph $G^+=(V,E\cup E^+)$, query $q$, result size $K$, search width $ef$, parameters $m, \beta, \eta$
    \Ensure Top-$K$ ANN of $q$ 
    \State Retrieve top-$m$ historical queries $\mathcal S(q)$ of $q$ using $G_{\mathcal H}$ 
    \State $\mathcal P(q)\gets\bigcup_{h\in\mathcal S(q)}\operatorname{NN}_k(h)$
    \State Compute $\delta(q,x)$ for all $x\in\mathcal P(q)$ and mark $x$ as visited 
    \State Compute $\ell$ via Eq.~\eqref{eq:entry-point-budget} and select $\mathcal P_\ell(q)$ from $\mathcal P(q)$
    \State $\mathcal C\gets \mathcal{P}_\ell(q)$, $\mathcal R\gets \mathcal{P}_\ell(q)$
    \State Compute $\rho_q$ via Eq.~\eqref{eq:initial-distance-cutoff} 
    \State Set $W\gets\max\{1,\lfloor\eta\,ef\rfloor\}$, $c\gets 0$

    \While{$\mathcal C\ne\varnothing$}
      \State Extract the closest vector $u$ to $q$ from $\mathcal C$
      \State \textbf{if} $|\mathcal R|\ge ef$ and $\delta(q,u)>\max_{x\in\mathcal R}\delta(q,x)$ \textbf{then break}
      \State $\mathit{progress}\gets\mathsf{false}$
      \For{each unvisited $v$ with $\langle u,v\rangle\in E \cup E^+$}
        \State Compute $\delta(q,v)$, mark $v$ as visited
        \If{$\delta(q,v)<\rho_q$ \textbf{and} $\bigl(|\mathcal R|<ef$ or $\delta(q,v)<\max_{x\in\mathcal R}\delta(q,x)\bigr)$}
          \State $\mathcal C\gets\mathcal C\cup\{v\}$, $\mathcal R\gets\mathcal R\cup\{v\}$
          \State \textbf{if} $|\mathcal R|>ef$ \textbf{then} remove the farthest vector from $\mathcal R$
        \If{$v \in \mathrm{Top}_K(\mathcal{R})$} $\textit{progress} \gets \texttt{true}$ \EndIf \Comment{Condition (i)}
        \If{$\delta(q, v) < \delta(q, u)$} $\textit{progress} \gets \texttt{true}$ \EndIf \Comment{Condition (ii)}
        \EndIf
      \EndFor
      \If{$|\mathcal R|\ge K$}
        \State \textbf{if} $\mathit{progress}$ \textbf{then} $c\gets 0$ \textbf{else} $c\gets c+1$
        \State \textbf{if} $c\ge W$ \textbf{then break}
      \EndIf
    \EndWhile
    \State \Return the top-$K$ vectors in $\mathcal R$
  \end{algorithmic}
\end{algorithm}

\subsection{Query-Adaptive Search-State Initialization}\label{sec:entry}
 
Traditional graph-based ANN indexes, such as HNSW and NSG, typically initialize search from index-provided entry points that are shared across queries. 
The search state is initialized with candidate set $\mathcal{C}$ and result set $\mathcal{R}$ containing the entry point. For example, HNSW starts from an entry point in the topmost layer and progressively descends through the hierarchy.
For an OOD query, a query-independent entry point may be far from some nearest neighbors, which can be dispersed in the high-dimensional space~\cite{roargraph}. Reaching these neighbors may therefore require traversing many intermediate vectors, increasing search cost.

Instead, we develop a query-adaptive search-state initialization technique that uses the relationship between a query $q$ and historical queries to select a group of promising base vectors for populating $\mathcal{R}$ and $\mathcal{C}$. Initializing the search with vectors relevant to $q$ can help the search reach its nearest neighbors more efficiently.

The idea is that, although a query is OOD with respect to the base data $\mathcal{D}$, it may be similar to historical queries used to construct the augmented graph $G^+$. We therefore retrieve historical queries close to $q$ and use their precomputed nearest neighbors as seeds to populate $\mathcal{R}$ and $\mathcal{C}$. Search on $G^+$ then proceeds from this query-adaptive search state, and thus we can reach the nearest neighbors of $q$ more efficiently than starting from a fixed entry point.

Specifically, we first retrieve the $m$ historical queries closest to the OOD query $q$, where $m$ is small (e.g., $m = 5$). A linear scan over $\mathcal H$ would compute the distance from $q$ to every historical query. To avoid this cost, we build an HNSW index $G_{\mathcal H}$ over $\mathcal H$ offline using the standard construction procedure. Each vertex represents a historical query $h \in \mathcal H$, and edges connect nearby historical queries. At query time, we search $G_{\mathcal H}$ for an approximate top-$m$ nearest-neighbor set for $q$, as shown in Line~1 in Algorithm~\ref{alg:online-search}. Since $m$ is small, this search can use a small search width and accounts for only a small fraction of the total query time, as shown in the time breakdown experiments in Section~\ref{exp:analysis}.

Let $\mathcal S(q)$ denote the $m$ historical queries that are closest to $q$. 
Intuitively, since $h$ in $\mathcal S(q)$ is close to $q$, the nearest neighbors of $h$ are likely to be close to $q$ as well. 
For each $h \in \mathcal S(q)$, their nearest neighbors in the base vectors $\mathcal{D}$, $\operatorname{NN}_k(h)$ are available. We merge these nearest-neighbor sets to get 
$$\mathcal P(q) = \bigcup_{h \in \mathcal S(q)} \operatorname{NN}_k(h).$$

Since the historical queries in $\mathcal{S}(q)$ lie in the same affinity region as $q$, their nearest-neighbor sets $\operatorname{NN}_k(h)$, for $h\in\mathcal{S}(q)$, may overlap while still containing distinct vectors. We deduplicate these sets when forming $\mathcal{P}(q)$; consequently, its size is typically smaller than $mk$. The overlaps indicate a shared region near $q$, while the distinct vectors can provide coverage of other nearby regions.

$\mathcal{P}(q)$ contains base vectors that are likely to be close to $q$. 
Thus, the vectors in $\mathcal{P}(q)$ provide promising starting points for searching from $q$. A straightforward approach is to compute their distances to $q$ and use them to initialize the result set $\mathcal{R}$ and candidate set $\mathcal{C}$. However, not every vector in $\mathcal{P}(q)$ is necessarily close to $q$: some nearest neighbors of the retrieved historical queries may be relatively far away and contribute little to the search. Including all of them in the search state may therefore require scanning the out-neighbors of many distant base vectors.

We initialize the search state with the $\ell$ vectors in $\mathcal{P}(q)$ that are closest to $q$, denoted by $\mathcal{P}_\ell(q)$. The number of selected vectors $\ell$ should increase with both the requested result size $K$ and the search width $ef$, which is the maximum number of vectors stored in $\mathcal R$ during beam search. A larger $ef$ allows the search to retain and explore more vectors, while a larger $K$ requires returning more results. To balance these factors without making the number of initial vectors grow linearly with $ef$, we use the geometric mean $\sqrt{Kef}$, scaled by a factor $\beta$ chosen by grid search. Since $ef$ may be smaller or larger than $K$, we take the maximum of $K$ and $\left\lceil\beta\sqrt{K\,ef}\right\rceil$. This ensures that at least $K$ vectors are selected when $\mathcal{P}(q)$ contains at least $K$ vectors. Finally, we ensure that the number of selected vectors does not exceed the number of candidates in $\mathcal{P}(q)$ to define $\ell$ in Eq.~\eqref{eq:entry-point-budget}.
Lines~2--4 show the pseudocode to get $\mathcal{P}_\ell(q)$.
\begin{equation}
  \ell
  = \min\left\{
      |\mathcal P(q)|,\,
      \max\left\{
        K,\left\lceil\beta\sqrt{K\,ef}\right\rceil
      \right\}
    \right\}.
  \label{eq:entry-point-budget}
\end{equation}

Although our method computes the distances from $q$ to all candidates in $\mathcal{P}(q)$ upfront, conventional entry-point-triggered search on the same augmented graph $G^+$ also computes many of these distances during graph traversal. For instance, across our five cross-modal datasets, when our method achieves Recall@100 $=0.95$, fixed entry-point search on $G^+$ at the same $ef$ evaluates $45.4\%$--$54.2\%$ of the candidates in $\mathcal{P}(q)$. Thus, our initialization computes many of these distances upfront and uses them to select $\mathcal{P}_\ell(q)$, yielding a more effective initial search state.

We then initialize the result set $\mathcal{R}$ and the candidate queue $\mathcal{C}$ with the $\ell$ vectors in $\mathcal{P}_\ell(q)$ at Line~5 in Algorithm~\ref{alg:online-search}, and trigger the beam search on the augmented base graph $G^+$ for an OOD query, with search optimizations described in Section~\ref{sec:stagnation-stop}.

\begin{figure}
    \centering
    \includegraphics[width=1\linewidth]{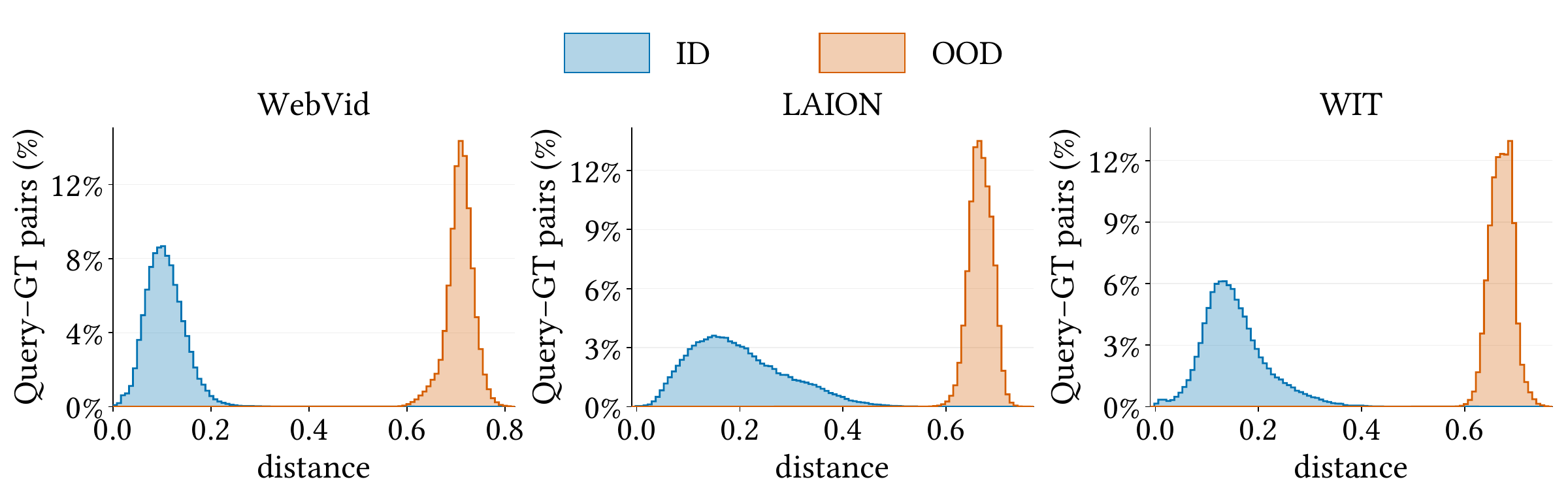}
    \vspace{-5mm}
    \caption{Distributions of top-100 nearest neighbor distances across datasets}
    \vspace{-3mm}
    \label{fig:stagnation}
\end{figure}

\subsection{Search Optimizations}\label{sec:stagnation-stop}
We perform search on  $G^+$ to find the nearest neighbors of $q$ (Lines~6--22 in Algorithm~\ref{alg:online-search}). To improve search efficiency, we introduce two optimizations: a distance cutoff $\rho_q$ to avoid admitting distant vectors into $\mathcal{C}$ and $\mathcal{R}$, and a progress-based stopping technique to terminate the search when the top-$K$ results in $\mathcal{R}$ stagnate. 
These optimizations are important for OOD queries, whose nearest neighbors are relatively far away and scattered across the graph. 

\stitle{Distance Cutoff}
In the initial iterations, when $\mathcal{R}$ is not yet full, standard beam search admits every encountered neighbor into $\mathcal{C}$ and $\mathcal{R}$, regardless of its distance from $q$. Although maintaining these sets incurs only modest overhead, such distant candidates may later be expanded, triggering unnecessary scans of their outgoing edges and additional distance computations.

Therefore, we introduce a distance cutoff $\rho_q$ and exclude from $\mathcal{C}$ and $\mathcal{R}$ any encountered vector whose distance to $q$ is at least the largest distance among the vectors in $\mathcal{P}_\ell(q)$. If $\mathcal{P}_\ell(q)$ contains at least $K$ vectors, then at least $K$ vectors are no farther from $q$ than this cutoff; an encountered vector at or beyond it cannot improve the top-$K$ distance threshold and need not be retained in $\mathcal{C}$ and $\mathcal{R}$.
Specifically, if $\mathcal{P}_\ell(q)$ contains at least $K$ vectors (i.e., $\ell \geq K$), we set $\rho_q$ to their largest distance; otherwise, we set $\rho_q = +\infty$, so the cutoff imposes no distance-based exclusion. Formally, we define $\rho_q$:
\begin{equation}
  \rho_q =
  \begin{cases}
    \displaystyle\max_{x\in \mathcal{P}_\ell(q)}\delta(q,x),
      & \ell\ge K,\\
    +\infty,
      & \ell<K.
  \end{cases}
  \label{eq:initial-distance-cutoff}
\end{equation}

This distance cutoff obtained at Line~6 in Algorithm~\ref{alg:online-search} is applied at Line~14 of Algorithm~\ref{alg:online-search}. When a neighbor $v$ is unvisited, if $\delta(q,v) \geq \rho_q$, we do not admit it into $\mathcal{C}$ or $\mathcal{R}$ and continue to the next neighbor. This prevents distant vectors from entering $\mathcal{C}$ and $\mathcal{R}$, avoiding their later expansion and reducing the number of outgoing edges that must be scanned.

\stitle{Progress-based Stopping Rules} 
Figure~\ref{fig:stagnation} compares the distributions of distances from OOD and in-distribution queries to their respective top-100 nearest neighbors. The distances for OOD queries are much larger and, more importantly, more tightly concentrated to a narrow range, making the nearest neighbors difficult to distinguish from other surrounding vectors.

Consequently, many surrounding intermediate vectors may have distances to $q$ close to those of the true nearest neighbors. The closest $K$ vectors in $\mathcal{R}$ may therefore remain unchanged over many iterations, yet the standard stopping condition may not be met: the farthest vector in $\mathcal{R}$ may still be farther from $q$ than the closest candidate in $\mathcal{C}$. The search then continues to expand candidates and scan their outgoing edges, even if these expansions do not improve the top-$K$ results, increasing search cost.

To address this issue, we introduce a progress-based stopping rule that terminates the search when no progress is made for a certain number of iterations, each of which inspects the neighbors of the closest candidate in $\mathcal{C}$. 

However, terminating the search too early may miss the true nearest neighbors, while continuing too long incurs unnecessary cost. 
Therefore, we first precisely define progress. When the search removes a candidate $u$ from $\mathcal{C}$ and scans its unvisited neighbors $v$ to compute their distances to $q$, progress is made if either of the following conditions holds:
\begin{enumerate}[label=(\roman*), leftmargin=*]
  \item a neighbor $v$ is admitted to $\mathcal{R}$ and ranks among its top-$K$ results, thereby improving the current top-$K$ results $\operatorname{Top}_K(\mathcal{R})$; 
  \item a neighbor $v$ is closer to $q$ than $u$, i.e., $\delta(q,v)<\delta(q,u)$, and is added to $\mathcal{C}$ for examination in a subsequent iteration.
\end{enumerate} 
Condition (ii) captures progress in exploring the graph toward the nearest neighbors: the closest candidate $u$ has a neighbor $v$ that is even closer to $q$. If the scan of $u$'s neighbors finds no neighbor $v$ with $\delta(q, v) < \delta(q, u)$, then the next iteration must start from a vector farther from $q$ than $u$. Therefore, when Condition (ii) is not met, the scanned vectors move progressively farther from $q$. 
These two conditions do not imply each other. When Condition (i) holds, the top-$K$ results are improved, but the closest candidate $u$ may still be closer to $q$ than all its neighbors. When Condition (ii) holds, a neighbor $v$ is closer to $q$ than $u$, but it may not enter $\operatorname{Top}_K(\mathcal{R})$.

We regard an iteration as making progress if at least one of these conditions holds; otherwise, it makes no progress. 
Once $|\mathcal{R}|\ge K$, we terminate the search after $W$ consecutive iterations make no progress. 
Because a larger $ef$ allows the search to explore more candidates, we allow more consecutive iterations without progress before terminating. 
Accordingly, we set  $W=\max\{1, \lfloor\eta\,ef\rfloor$\}, where $\eta$ is a scaling factor, and the minimum value of $W$ is 1.

In Algorithm \ref{alg:online-search}, at Line 7, we set $W$ and a counter $c$ to track the number of consecutive iterations without progress. 
In an iteration, the closest candidate $u$ is extracted from $\mathcal{C}$ to inspect its neighbors (Lines~8--9). We utilize a boolean variable $\mathit{progress}$ to track whether the current iteration makes progress (Line~11, initialized to \textsf{false}). 
If a neighbor $v$ is admitted into $\mathcal{R}$ and ranks among its top-$K$ results, we  set $\mathit{progress}$ to be \textsf{true} (Line~17).
If a neighbor $v$ is admitted into $\mathcal{C}$ and is closer to $q$ than $u$, we also set $\mathit{progress}$ to be \textsf{true} (Line~18).
After inspecting all neighbors of $u$, once $|\mathcal{R}| \ge K$ (Line~19), we reset $c$ to zero if $\mathit{progress}$ is \textsf{true} and increment $c$ by one otherwise (Line~20). When $c$ reaches $W$, meaning that $W$ consecutive iterations have made no progress, we terminate the search (Line~21).

\section{Experiments}

\begin{table}[t]
  \caption{Dataset statistics. $N$, $T$, and $Q$ denote the numbers of base vectors, historical queries, and evaluation queries, respectively; Dim denotes vector dimensionality; Metric denotes the distance function.}
  \label{tab:datasets}
  \centering
  \resizebox{0.95\linewidth}{!}{
  \begin{tabular}{cccccc}
    \toprule
    Dataset & $N$ & $T$ & $Q$ & Dim & Metric \\
    \midrule
    WebVid & 2,505,000 & 2,500,000 & 10,000 & 512 & Cosine\\
    WIT & 5,000,000 & 5,000,000 & 10,000 & 512 & Cosine \\
    LAION & 10,004,480 & 10,004,480 & 10,000 & 512 & Inner Product \\
    T2I & 10,000,000 & 10,000,000 & 10,000 & 200 & Cosine \\
    MainSearch & 11,182,671 & 1,000,000 & 50,000 & 256 & Inner Product \\
    \hline
    SIFT & 10,000,000 & 10,000,000 & 10,000 & 128 & Euclidean\\
    DEEP & 10,000,000 & 10,000,000 & 10,000 & 96 & Inner Product \\
    \bottomrule
  \end{tabular}
  }
  \vspace{-2mm}
\end{table}

We conduct extensive experiments to evaluate the effectiveness and efficiency of \ours and existing OOD ANNS methods. Experiments are performed on an Ubuntu 20.04 server equipped with an Intel Xeon Silver 4314 CPU (2.40 GHz) and 128 GB of memory.  

\begin{figure*}[!t]
 \centering\captionsetup{skip=1pt}
 \includegraphics[width=0.6\textwidth]{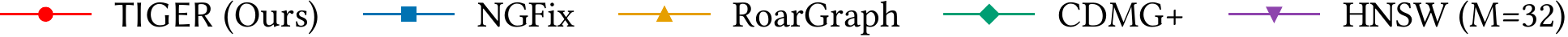}
 \vspace{1mm}
    \begin{tabular}{@{}c@{\hspace{2pt}}c@{\hspace{2pt}}c@{\hspace{2pt}}c@{\hspace{2pt}}c@{}}
    \hspace{-6pt}\includegraphics[width=0.21\textwidth]{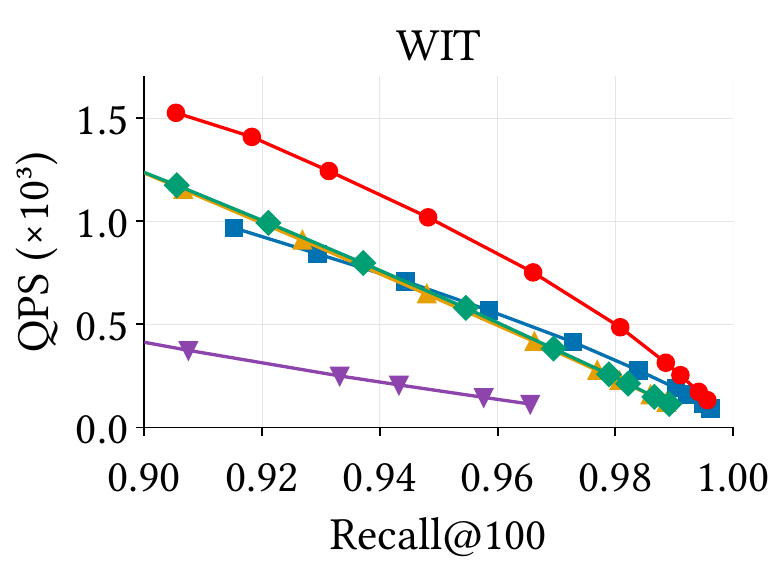} &\hspace{-6pt}\includegraphics[width=0.21\textwidth]{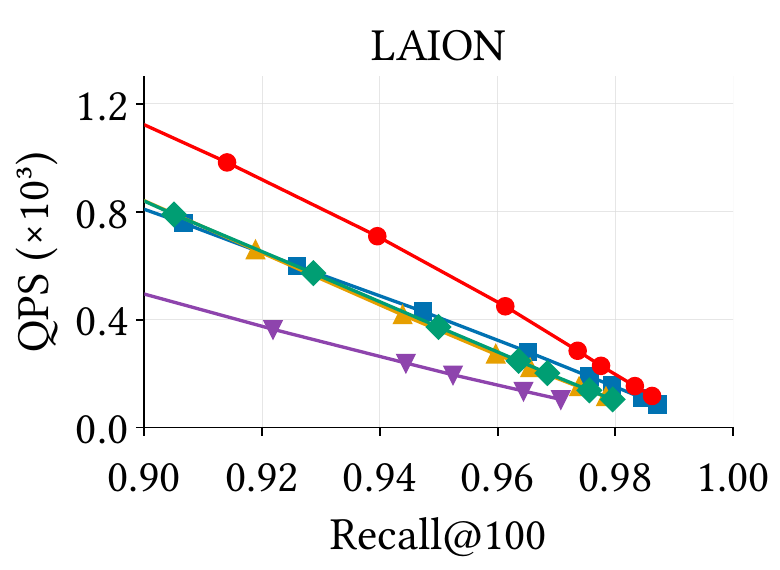} & \hspace{-6pt}\includegraphics[width=0.21\textwidth]{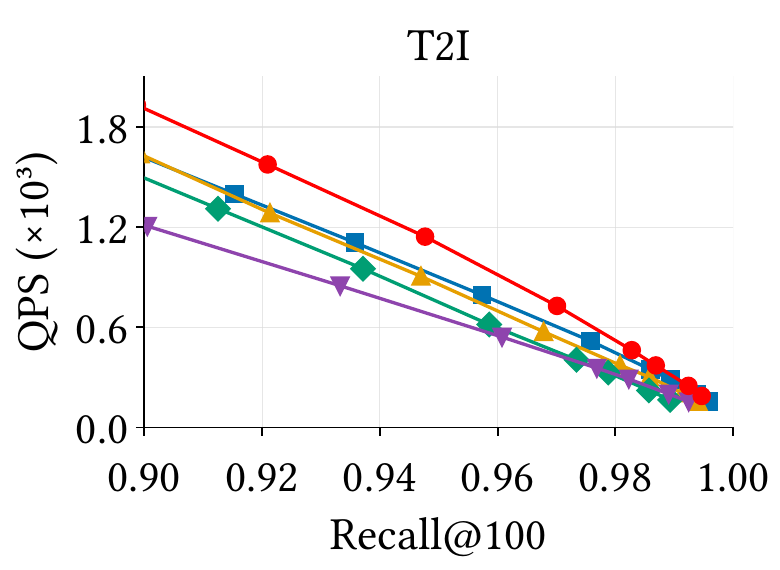} & \hspace{-6pt}\includegraphics[width=0.21\textwidth]{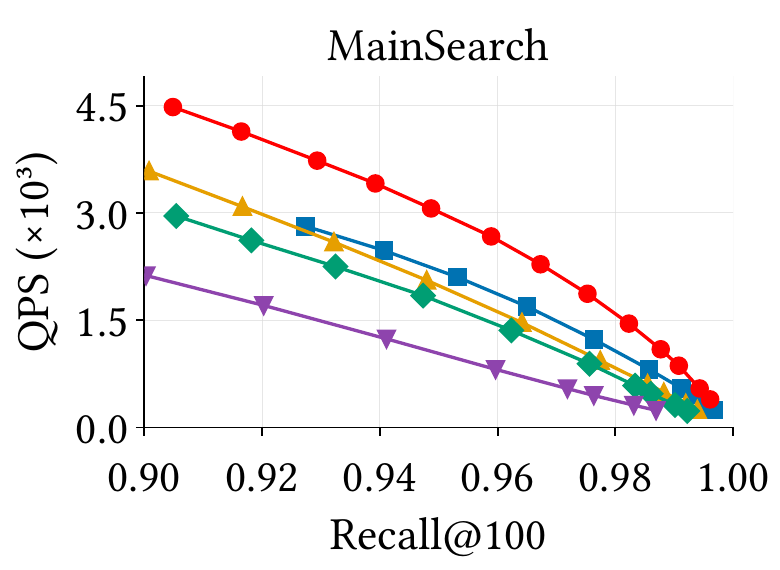} & \hspace{-6pt}\includegraphics[width=0.21\textwidth]{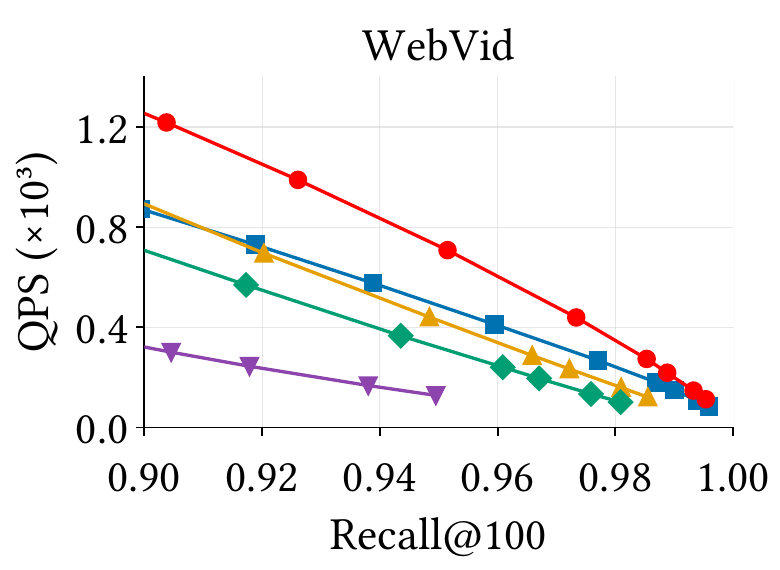}  \\[-3pt]
          
    \hspace{-6pt}\includegraphics[width=0.21\textwidth]{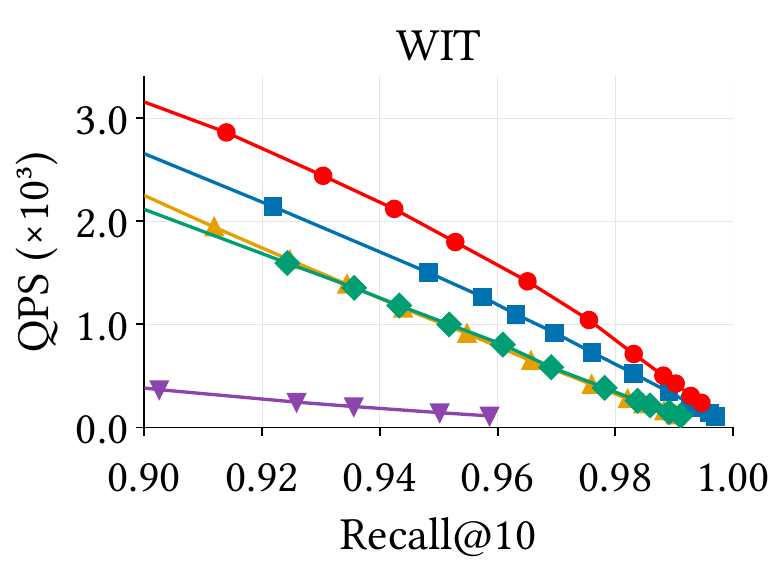} &\hspace{-6pt}\includegraphics[width=0.21\textwidth]{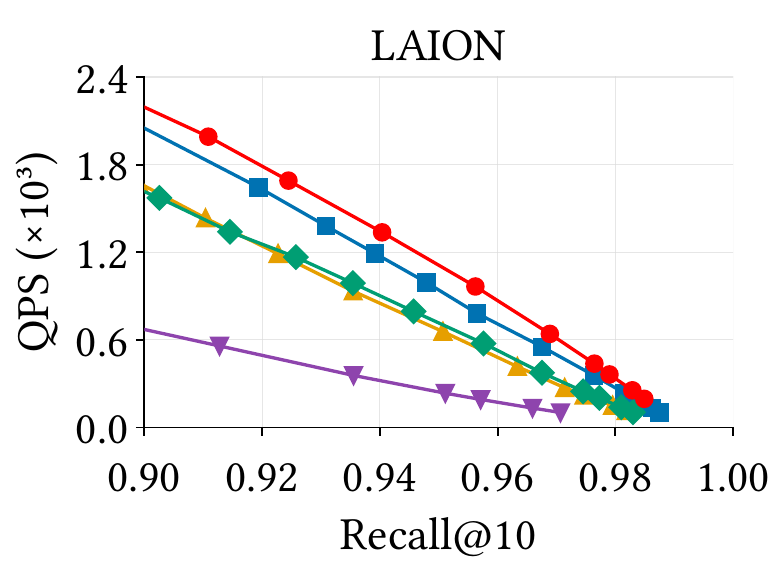} & \hspace{-6pt}\includegraphics[width=0.21\textwidth]{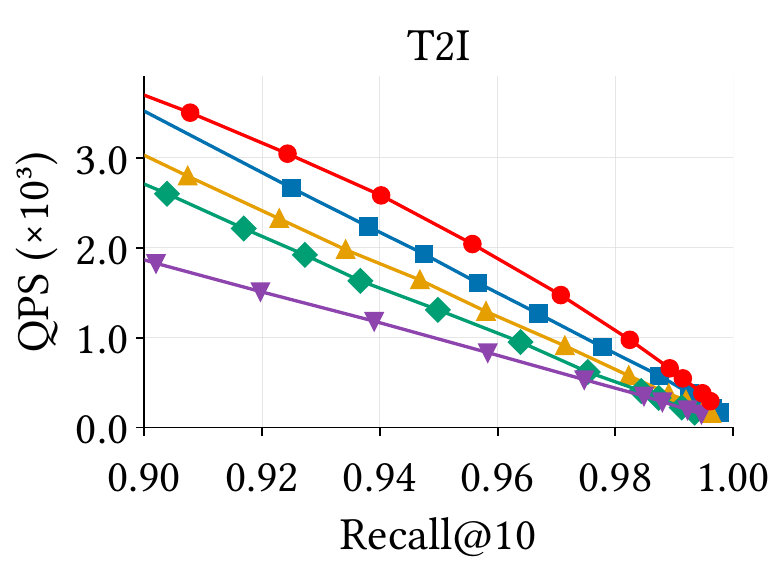} & \hspace{-6pt}\includegraphics[width=0.21\textwidth]{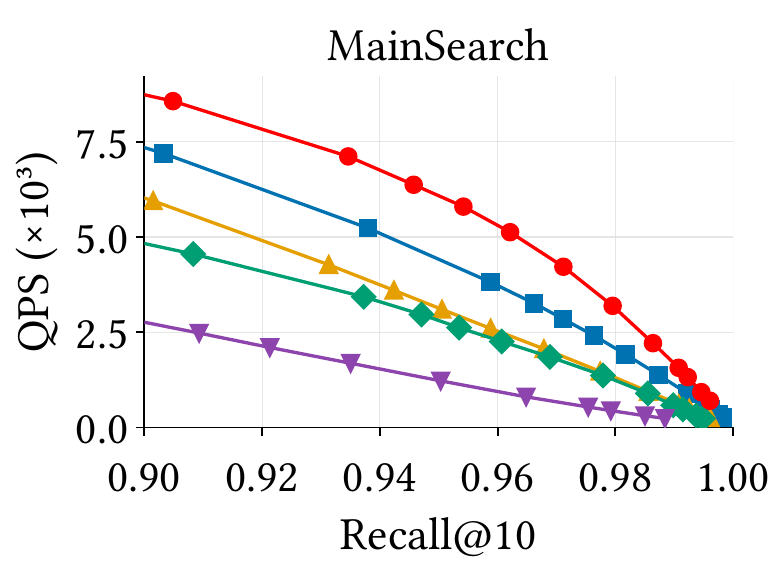} & \hspace{-6pt}\includegraphics[width=0.21\textwidth]{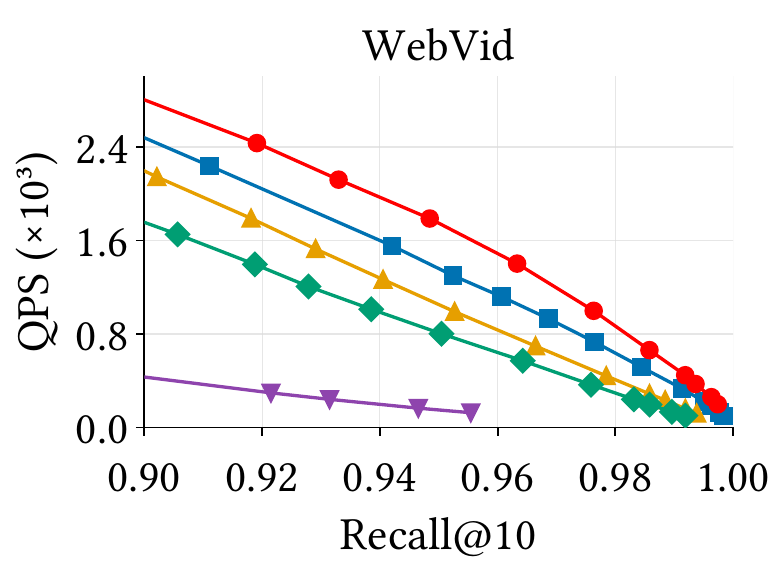} \\
     \end{tabular}
     \vspace{1mm}
     \caption{OOD ANNS performance on cross-modal datasets.}
    \label{fig:recallqps}
\end{figure*}

\subsection{Experimental Setup}

\stitle{Datasets}
We evaluate OOD ANNS on five large-scale cross-modal datasets and ID ANNS on two single-modal datasets. Table~\ref{tab:datasets} summarizes their statistics and distance metrics.  
For WebVid~\cite{webvid}, base vectors are video embeddings and queries are text embeddings. For WIT~\cite{wit,leanvec}, T2I~\cite{t2i}, and LAION~\cite{laion}, base vectors are image embeddings and queries are text embeddings. MainSearch~\cite{ngfix,mainsearch} uses base vectors combining text and image embeddings, with both text and image queries. We also evaluate ID ANNS on SIFT~\cite{sift} and DEEP~\cite{deep}. For each dataset, historical and test queries are generated using the same embedding model. Test queries and their ground-truth neighbors are reserved for evaluation and are not used in any other procedure.
Unless otherwise specified, all methods use 20\% of historical queries for index construction. For MainSearch, whose historical-query set is small relative to its base-vector set, we use all 100\% historical queries.

\stitle{Methods and Parameters} We compare \ours with NGFix~\cite{ngfix}, RoarGraph~\cite{roargraph}, CDMG+~\cite{cdmg}, and HNSW~\cite{hnsw}. We omit other graph-based methods, including NSG~\cite{nsg} and RobustVamana~\cite{ooddiskann}, from the plots because prior studies~\cite{roargraph,ngfix,cdmg} report that they are already outperformed by the existing methods.
For HNSW, we use $M=32$ and a construction search width of $ef_{\mathrm{con}}=500$. For NGFix, we set $M=16$ and the extra-edge budget to $M_{\mathrm{EX}}=48$, and use its recommended repair settings: NGFix$(100,100)$ and NGFix$(10,10)$ for neighborhood size and Escape Hardness threshold, respectively, followed by RFix$(10,1500)$ for neighborhood size and candidate search capacity. For RoarGraph, we use its recommended construction parameters: bipartite query degree $M_{\mathrm{sq}}=100$, projected out-degree bound $M_{\mathrm{pjbp}}=35$, and neighbor-selection queue capacity $L_{\mathrm{pjpq}}=500$. For CDMG+, we set the threshold parameter to $0.01$, the best value found by grid search.

For \ours, following NGFix, we use the same base graph: the bottom layer of HNSW. For all datasets, we construct our graph index $G^+$ with $M=16$, $M_{\mathrm{add}}=48$, and $ef_{\mathrm{con}}=500$. The historical-query batch size is $200,000$, and $ef_{\mathrm{sim}}=50$, except on MainSearch, where it is $30$.
For the auxiliary graph index over historical queries, we set the maximum degree to 16 and $ef_{\mathrm{con}}=50$. During online search, we retrieve the top-$m=5$ closest historical queries using a search width of 10, and set $\beta=0.6$ and $\eta=0.15$ across all datasets.

\stitle{Evaluation Metrics} Following prior works, we use Recall$@K$ and relative distance error (rderr$@K$) as the accuracy metrics, where 
$K=100$ by default. Let $\operatorname{NN}_K(q,i)$ denote the ground-truth $i$-th nearest neighbor of query $q$, and $\operatorname{ANN}_K(q,i)$ denote the $i$-th nearest neighbor returned by a method. Then, the two metrics are defined as $\mathrm{Recall@}K  =\frac{|\operatorname{NN}_K(q)\cap \operatorname{ANN}_K(q)|}{K}$, and $  \mathrm{rderr@}K  = \frac{1}{K} \sum_{i} \left(\frac{\delta(\operatorname{ANN}_K(q,i),q)}{\delta(\operatorname{NN}_K(q,i),q)} - 1\right)$.
For efficiency metrics, we apply Queries-Per-Second (QPS) and Number of Distance Calculations (NDC).
For each method, we vary the search width $ef$ to obtain the performance curves, and utilize 32 threads for index construction and a single thread for online search.

\subsection{Overall Performance}
\label{sec:exp-search}

\stitle{OOD Search Performance}  
Figure~\ref{fig:recallqps} presents the Recall@100-QPS and Recall@10-QPS curves across all five cross-modal datasets. The results demonstrate that \ours consistently outperforms all baseline methods on every dataset. In the top row of Figure~\ref{fig:recallqps}, \ours consistently achieves  the highest QPS across the entire recall range. Specifically, at Recall@100$=0.95$, \ours achieves up to $2.3\times$ the QPS of the OOD baselines (NGFix, RoarGraph, and CDMG+), and up to $5.7\times$ that of HNSW.
On MainSearch, \ours reaches about $3.0\times 10^3$~QPS at $\mathrm{Recall@100}=0.95$, substantially outperforming NGFix ($2.1\times 10^3$~QPS), RoarGraph ($1.8\times 10^3$~QPS), CDMG+ ($1.6\times 10^3$~QPS), and HNSW ($0.95\times 10^3$~QPS). 
Also observe that on some datasets, e.g., WIT and WebVid, the best recall achieved by RoarGraph and CDMG+ is inferior (below 0.99 even at $ef=2000$), while \ours and NGFix are close to 1.
On MainSearch at $\mathrm{Recall@100}=0.99$, 
\ours reaches $920.9$~QPS, achieving $1.52\times$ the QPS of NGFix ($605.6$~QPS), $2.21\times$ that of RoarGraph ($416.4$~QPS).
Standard HNSW performs the worst across all datasets because its graph is constructed solely from base vectors, and it may not even achieve high recall on OOD queries. For example, even at large $ef=2000$, it only reaches Recall@100$=0.966$ on WIT and Recall$@100=0.950$ on WebVid.
The performance gap among all methods narrows on T2I, since the query-base vector data distribution shift is milder than other datasets, as reflected by the Wasserstein distance ratio ($1.28\times$ on T2I versus $2.28\times$ on WebVid). Nevertheless, \ours still outperforms existing methods.

The second row of  Figure~\ref{fig:recallqps} shows the Recall@10-QPS curves.
Getting top-10 nearest neighbors is relatively easier than top-100, so all methods achieve higher QPS than in the top row, while the advantage of \ours over all baselines remains clear. For example, on MainSearch at 
Recall@10$=0.95$, \ours achieves 
$6.08\times 10^3$~QPS, outperforming NGFix ($4.41\times10^3$~QPS), RoarGraph ($3.13\times10^3$~QPS), CDMG+ ($2.81\times10^3$~QPS), and HNSW ($1.23\times10^3$~QPS).

\begin{figure}[!t]
    \centering
    \captionsetup[subfigure]{skip=1pt}
    \captionsetup{skip=3pt}
    \includegraphics[width=1.05\linewidth]{figure/legends_tigas.pdf}
    
    \vspace{-2pt}\begin{tabular}{@{}c@{\hspace{2pt}}c@{}}
    
\begin{subfigure}[t]{0.49\linewidth}
    \includegraphics[width=\linewidth]{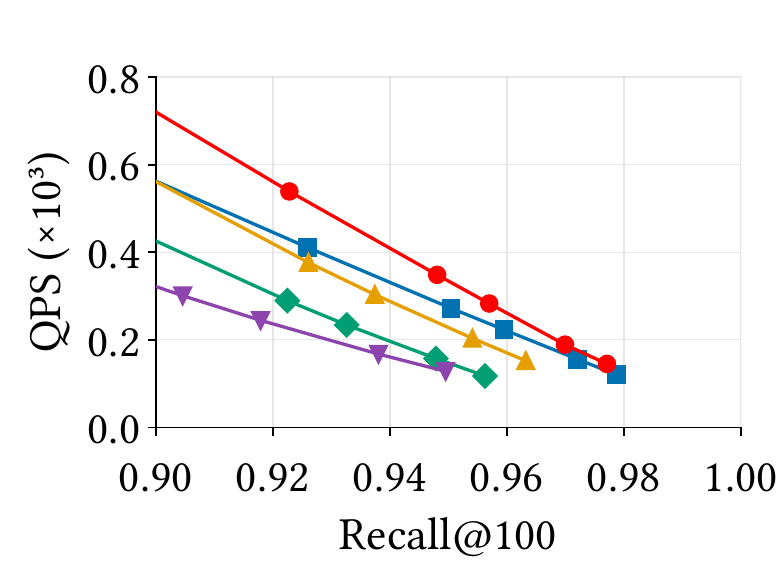}
    \caption{WebVid (1\%)}\label{fig:trainworkload_a}
\end{subfigure}
    &
\begin{subfigure}[t]{0.49\linewidth}
    \includegraphics[width=\linewidth]{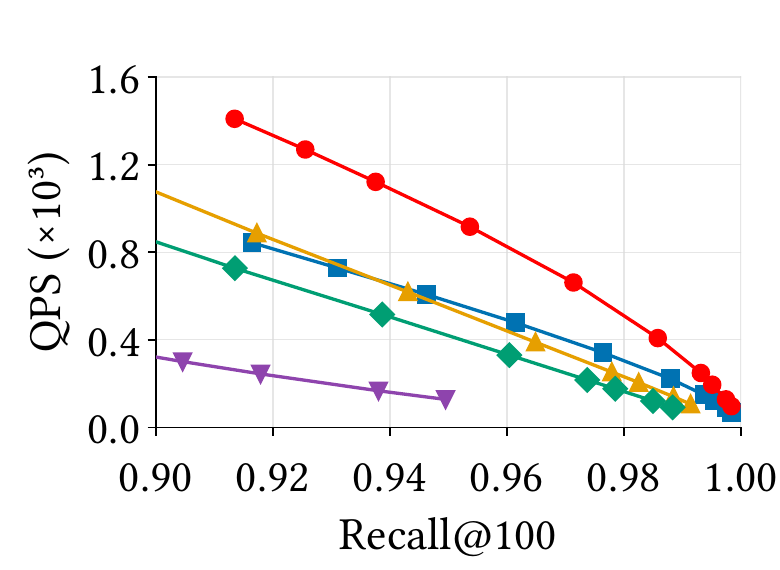}
    \caption{WebVid (100\%)}\label{fig:trainworkload_b}
\end{subfigure}\\[-2pt]
\begin{subfigure}[t]{0.49\linewidth}
    \includegraphics[width=\linewidth]{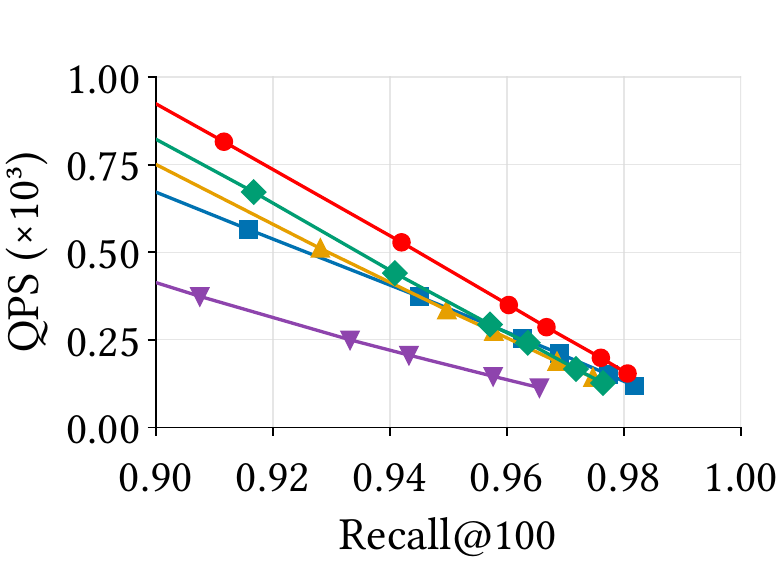}
    \caption{WIT (1\%)}\label{fig:trainworkload_c}
\end{subfigure}&
\begin{subfigure}[t]{0.49\linewidth}
    \includegraphics[width=\linewidth]{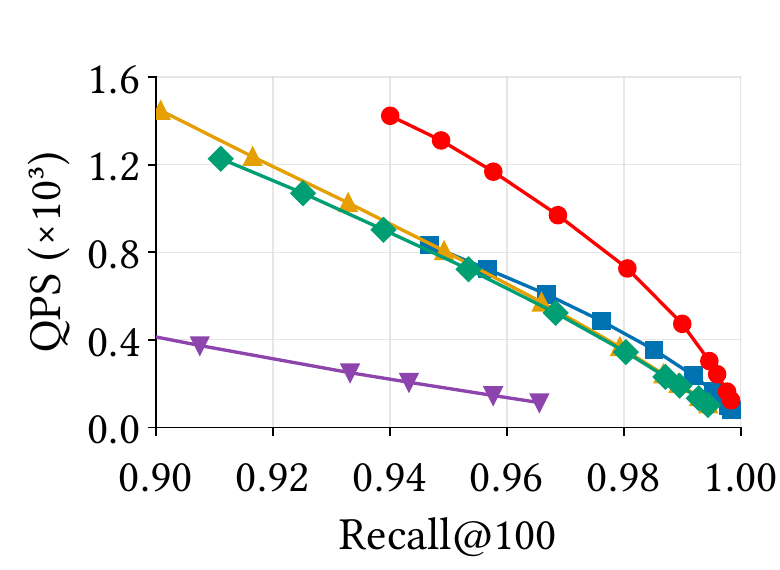}
    \caption{WIT (100\%)}\label{fig:trainworkload_d}
\end{subfigure}\\[-2pt]

\end{tabular}
    \caption{OOD performance under varying historical query sizes.}
    \label{fig:trainworkload}
\end{figure}

\begin{figure}[t]
    \centering
    \captionsetup{skip=1pt}
    \begin{tabular}{@{}c@{\hspace{2pt}}c@{}}
    \multicolumn{2}{c}{\includegraphics[width=1.05\linewidth]{figure/legends_tigas.pdf}}\\[-2pt]
        \includegraphics[width=0.49\linewidth]{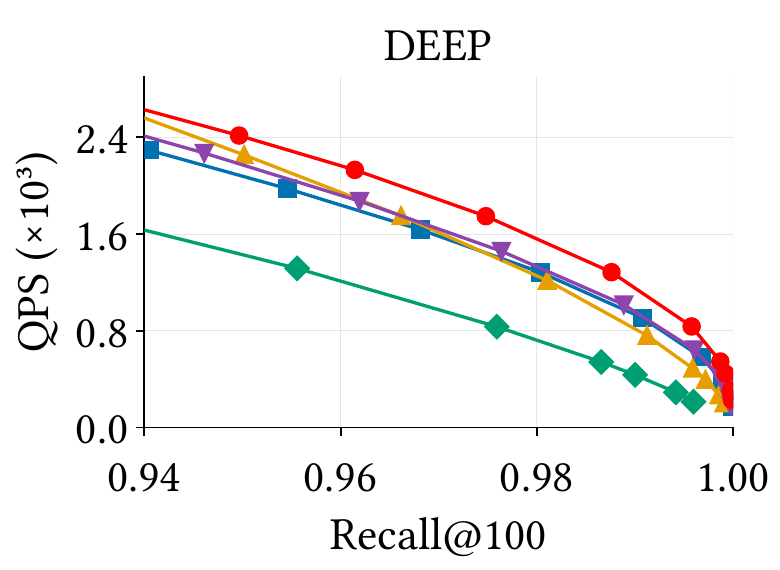}\hspace{-6pt} & \hspace{-5pt}\includegraphics[width=0.49\linewidth]{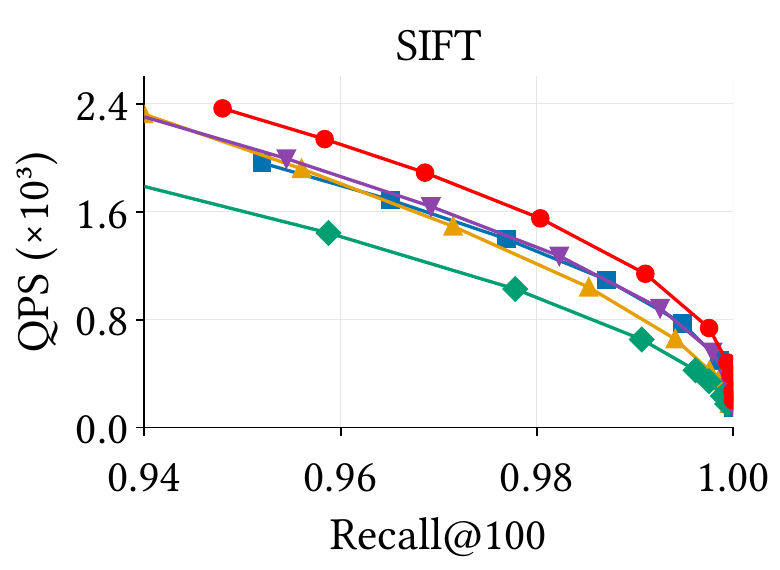} \\
    \end{tabular}
    \caption{In-distribution ANNS performance.}
    \label{fig:id}
    \vspace{-2mm}
\end{figure}

\stitle{OOD Performance with Varying Historical Query Size}
In the preceding experiments, we use 20\% of the historical queries for most datasets, except MainSearch. Figure~\ref{fig:trainworkload} compares \ours and the baselines on WebVid and WIT when the historical query set contains 1\% or 100\% of all historical queries. Generally, increasing the number of historical queries improves the QPS of \ours, which also outperforms all baselines in these settings. 
At $\mathrm{Recall@100}=0.95$, increasing the historical query set from 1\% to 100\% raises the QPS of \ours by $3.0\times$ on WebVid (from $0.34\times 10^3$ to $1.01\times 10^3$) and $2.9\times$ on WIT (from $0.45\times 10^3$ to $1.29\times 10^3$). The gains also widen the QPS gap between \ours and each of NGFix and RoarGraph.

\stitle{ID Search Performance} 
Our indexing and query techniques target OOD ANNS, but they can also improve performance on ID queries. Figure~\ref{fig:id} shows the Recall-QPS curves for ID queries on DEEP and SIFT, two single-modal datasets.
As expected, HNSW and the OOD methods all achieve strong performance on these ID workloads. Nevertheless, \ours outperforms the baselines. For example, at Recall@100$=0.98$ on SIFT, \ours achieves $1.17\times$ the QPS of HNSW and $1.20\times$--$1.62\times$ the QPS of NGFix, RoarGraph, and CDMG+.

\begin{table}[t]
    \centering\small
    \caption{Indexing time (minutes).}
    \label{tab:indextime}
    \vspace{-1mm}
    \renewcommand{\arraystretch}{0.95}
    \resizebox{0.9\linewidth}{!}{
    \begin{tabular}{cccccc}
        \toprule
        Method & LAION & T2I & MainSearch & WebVid & WIT \\
        \midrule
        \ours (Ours)
        & 109.60 & 49.80 & 48.94 & 25.21 & 48.48 \\
        NGFix 
        & 112.90 & 50.78 & 45.91 & 25.32 & 48.06 \\
        RoarGraph 
        & 143.98 & 69.18 & 53.49 & 29.37 & 53.47 \\
        CDMG+ 
        & 221.32 & 112.70 & 113.70 & 47.05 & 79.33 \\
        HNSW
        & 147.55 & 68.92 & 54.37 & 32.25 & 63.07 \\
        \bottomrule
    \end{tabular}
    }
    \vspace{-2mm}
\end{table}

\begin{table}[t]
    \centering\small
    \caption{Index size (GiB).}
    \label{tab:indexsize}
    \vspace{-3mm}
    \renewcommand{\arraystretch}{0.95}
    \resizebox{0.9\linewidth}{!}{
    \begin{tabular}{cccccc}
        \toprule
        Method & LAION & T2I & MainSearch & WebVid & WIT \\
        \midrule
        \ours (Ours)
        & 1.366 & 1.403 & 1.049 & 0.317 & 0.649 \\
        NGFix 
        & 1.383 & 1.430 & 0.973 & 0.309 & 0.614 \\
        RoarGraph 
        & 1.132 & 1.243 & 0.886 & 0.240 & 0.524 \\
        CDMG+ 
        & 1.201 & 1.216 & 1.022 & 0.269 & 0.588 \\
        HNSW
        & 1.192 & 1.444 & 1.017 & 0.274 & 0.621 \\
        \bottomrule
    \end{tabular}
    }
    \vspace{-1mm}
\end{table}

\begin{table}[!t]
\centering
\caption{Average  out-degree on base-vector graph index. }
\label{tab:edgecount}
\vspace{-3mm}
\renewcommand{\arraystretch}{0.95}
\resizebox{0.88\linewidth}{!}{

\begin{tabular}{c ccccc}
\toprule
Method & LAION & T2I & MainSearch & WebVid & WIT \\
\midrule
\ours (Ours) & 25.24 & 26.20 & 18.34 & 22.90 & 23.78 \\
NGFix        & 28.05 & 29.78 & 18.57 & 25.37 & 25.82 \\
RoarGraph    & 29.37 & 32.35 & 20.28 & 24.68 & 27.14 \\
CDMG+        & 31.22 & 31.73 & 23.54 & 27.69 & 30.55 \\
HNSW         & 29.23 & 36.04 & 21.66 & 26.61 & 30.62 \\
\bottomrule
\end{tabular}
}
\end{table}

\stitle{Indexing Overhead}
Table~\ref{tab:indextime} reports indexing time. \ours is faster than RoarGraph and CDMG+ and comparable to NGFix. On LAION, \ours takes $109.60$~minutes, compared with $112.90$~minutes for NGFix, $143.98$~minutes for RoarGraph that is 1.31 times of \ours, and $221.32$~minutes for CDMG+ that is 2.02 times of \ours. 
Our indexing comprises base-graph construction, offline graph augmentation, and construction of an auxiliary index over historical queries. Unlike RoarGraph and CDMG+, which build a specialized base graph, \ours and NGFix can augment an existing HNSW bottom-layer graph. Base-graph construction dominates the time. For example, on LAION, it accounts for $94.00\%$ of the time, while our graph augmentation and auxiliary-index construction together account for the remaining $6.00\%$.
On an existing base graph, \ours's remaining stages take $4.08$~min on T2I and $6.58$~min on LAION, reducing incremental construction time by $19.37\%$ and $33.40\%$, respectively, relative to NGFix ($5.06$~min and $9.88$~min).

Table~\ref{tab:indexsize} reports the index size of each method.
The index size of \ours includes the augmented graph $G^+$ and the auxiliary index over historical queries. 
The index size of \ours is comparable to existing methods. 
Considering only the augmented graph $G^+$, \ours has a lower average out-degree than NGFix, RoarGraph, and CDMG+ on all datasets, as indicated by the average out-degrees reported in Table~\ref{tab:edgecount}. 
For example, on LAION, \ours has the lowest average out-degree, at 25.24, whereas the corresponding out-degrees for NGFix, RoarGraph, and CDMG+ are 28.05, 29.37, 31.22, respectively. 
This indicates that we add fewer edges to the base graph, but we still achieve better search performance, as shown in Figure~\ref{fig:recallqps}, validating the effectiveness of our techniques developed for both indexing in Section~\ref{sec:indexing} and online search in Section~\ref{sec:method-online-search}.

\subsection{Experimental Analysis}
\label{exp:analysis}

\stitle{Query Time Breakdown} 
Table~\ref{tab:timebreakdown} 
breaks down the average per-query latency of \ours in $\mu s$  at Recall@100$=0.95$, including the time to retrieve top-$m$ closest historical queries (Hist. Ret.), compute distances to get  $\mathcal{P}_\ell(q)$ to initialize the search state $\mathcal{R}$ and $\mathcal{C}$ (Search Init.), and the remaining search (Remaining). 
Observe that the time of query-adaptive search-state initialization in Section~\ref{sec:entry} includes the first two parts, which together account for a minor portion of the total query time.

\begin{table}[t]
    \centering
    \caption{Query time breakdown of \ours at Recall@100 $= 0.95$ ($\boldsymbol\mu $s/query).}
    \label{tab:timebreakdown}
    \vspace{-2mm}
    \renewcommand{\arraystretch}{0.956}
    \resizebox{\linewidth}{!}{
    \begin{tabular}{cccccc}
        \toprule
        Data & Hist. Ret. & Search Init. & Remaining & Total ($\mu\text{s}$) \\
        \midrule
        LAION       & 74.73 (4.51\%) & 108.87 (6.57\%) & 1472.74 (88.92\%) & 1656.33 \\
        T2I         & 41.75 (4.76\%) & 71.59 (8.16\%)  & 763.71 (87.08\%)  & 877.04  \\
        MainSearch  & 27.20 (8.29\%) & 66.71 (20.33\%) & 234.27 (71.38\%)  & 328.19  \\
        WebVid      & 67.46 (4.98\%) & 104.37 (7.70\%) & 1183.64 (87.32\%) & 1355.47 \\
        WIT         & 56.99 (5.75\%) & 95.80 (9.67\%)  & 838.22 (84.58\%)  & 991.01  \\
        \bottomrule
    \end{tabular}
    }
    \vspace{-2mm}
\end{table}

\begin{figure}
    \centering
    \captionsetup{skip=1pt}
    \begin{tabular}{@{}c@{\hspace{2pt}}c@{}}
    \multicolumn{2}{c}{\includegraphics[width=1.02\linewidth]{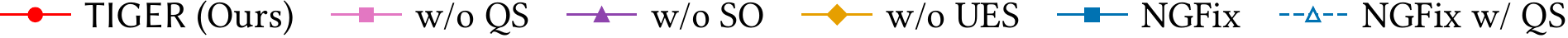}}\\[-3pt]
        \includegraphics[width=0.49\linewidth]{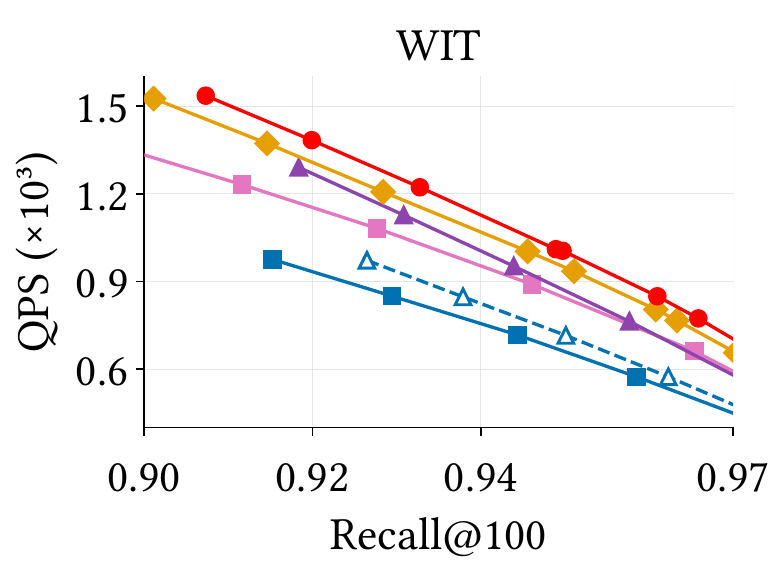} & \includegraphics[width=0.49\linewidth]{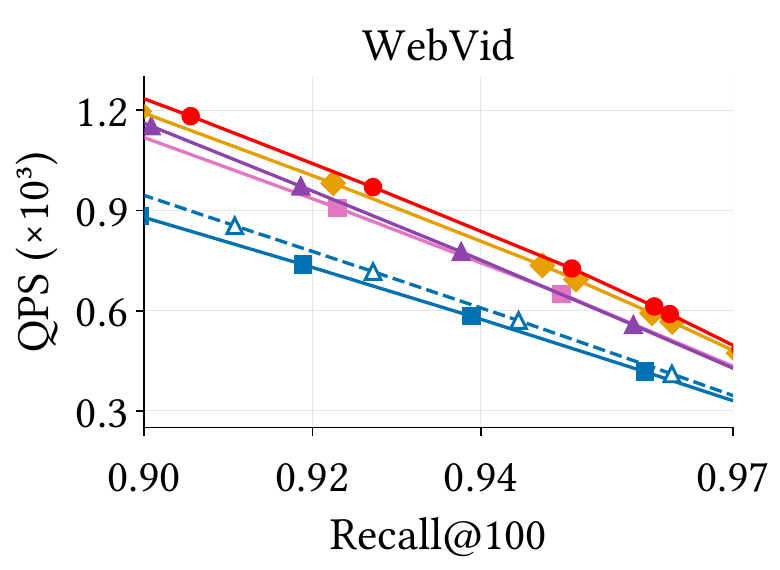} 

    \end{tabular}
    \vspace{-1mm}
    \caption{Ablation study.}
    \label{fig:search ablation}
    \vspace{-2mm}
\end{figure}

\stitle{Ablation Study} We ablate the key components of \ours using three variants: (i) \textit{w/o QS}, which disables query-adaptive search-state initialization in Section~\ref{sec:entry}; (ii) \textit{w/o SO}, which disables the search optimizations in Section~\ref{sec:stagnation-stop}; and (iii) \textit{w/o UES}, which replaces our utility-based edge selection in Section~\ref{sec:edge-selection} with the standard HNSW pruning heuristic.
As shown in Figure~\ref{fig:search ablation}, \ours with all components achieves the highest QPS across the recall range on WIT and WebVid, while each ablated variant performs worse, demonstrating the effectiveness of each component. Query-adaptive search-state initialization contributes the most to QPS improvement because it directly populates $\mathcal{R}$ and $\mathcal{C}$ with nearby base vectors, allowing the search to proceed without traversing many intermediate vectors. Applying it to NGFix (\textit{NGFix w/ QS}) also improves QPS over NGFix, while \ours still outperforms \textit{NGFix w/ QS}. Utility-based edge selection improves index edge quality by retaining high-utility edges. Search optimizations reduce unnecessary distance computations and terminate the search early when progress stalls, improving search performance.

\begin{figure}
    \centering
    \captionsetup{skip=1pt}
    \begin{tabular}{@{}c@{\hspace{2pt}}c@{}}
    
    \multicolumn{2}{c}{\includegraphics[width=\linewidth]{figure/legends_tigas.pdf}}\\[-2pt]
        \includegraphics[width=0.5\linewidth]{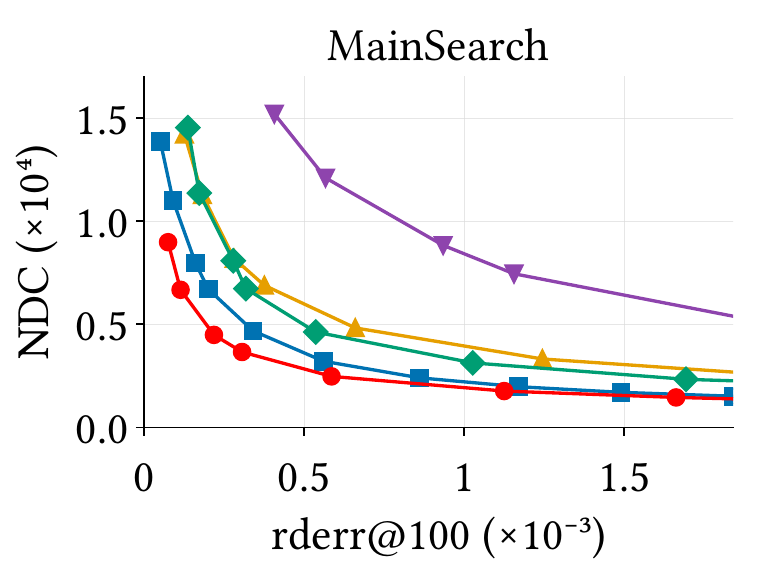} & \includegraphics[width=0.5\linewidth]{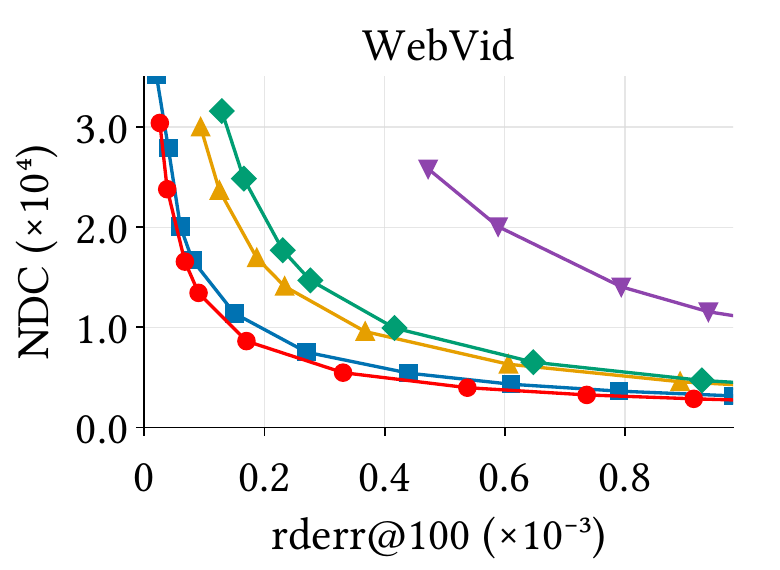} \\

    \end{tabular}
    \vspace{-1mm}
    \caption{NDC-rderr performance.}
    \label{fig:nderr}
    \vspace{-2mm}
\end{figure}

\stitle{Distance Computation and rderr} 
In addition to the QPS--recall results, Figure~\ref{fig:nderr} compares the methods in terms of NDC and $\mathrm{rderr@100}$. \ours achieves the best trade-off, requiring fewer distance computations to attain a given relative distance error. This result is consistent with the role of our online search techniques (Section~\ref{sec:method-online-search}): query-adaptive initialization, distance cutoff, and progress-based stopping reduce unnecessary search work while maintaining accuracy. The results also indicate that the edges constructed by our offline indexing techniques (Section~\ref{sec:indexing}) support efficient search.

\begin{figure}\captionsetup{skip=1pt}
\captionsetup[subfigure]{skip=1pt}

\begin{tabular}{@{}c@{\hspace{2pt}}c@{}}
    
    \multicolumn{2}{c}{\includegraphics[width=0.9\linewidth]{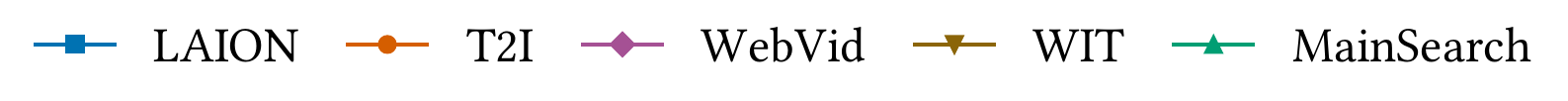}}\\
    \begin{subfigure}[t]{0.5\linewidth}
    \includegraphics[width=\linewidth]{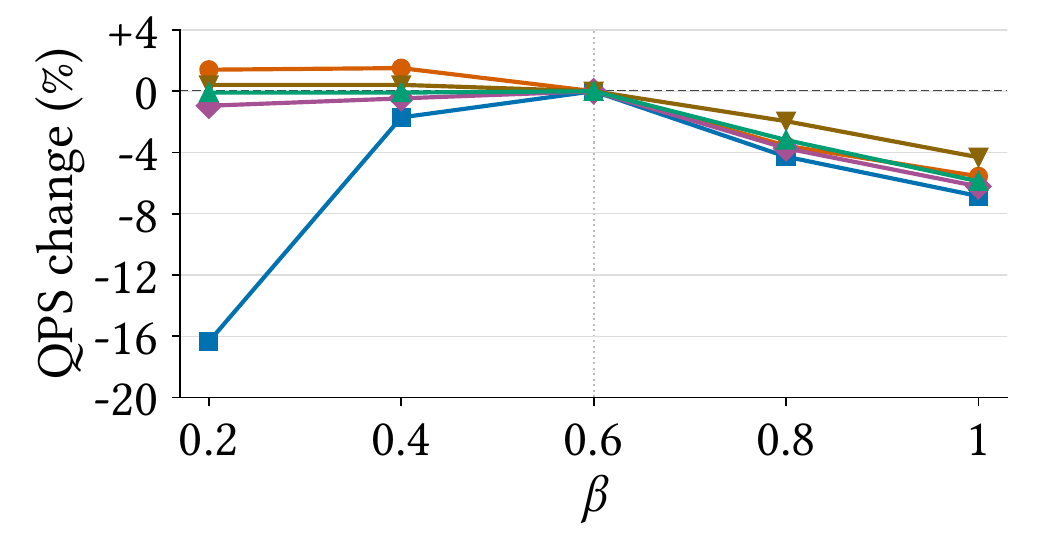}
    \caption{Vary $\beta$}\label{fig:ablationpara_a}
\end{subfigure} & \begin{subfigure}[t]{0.5\linewidth}
    \includegraphics[width=\linewidth]{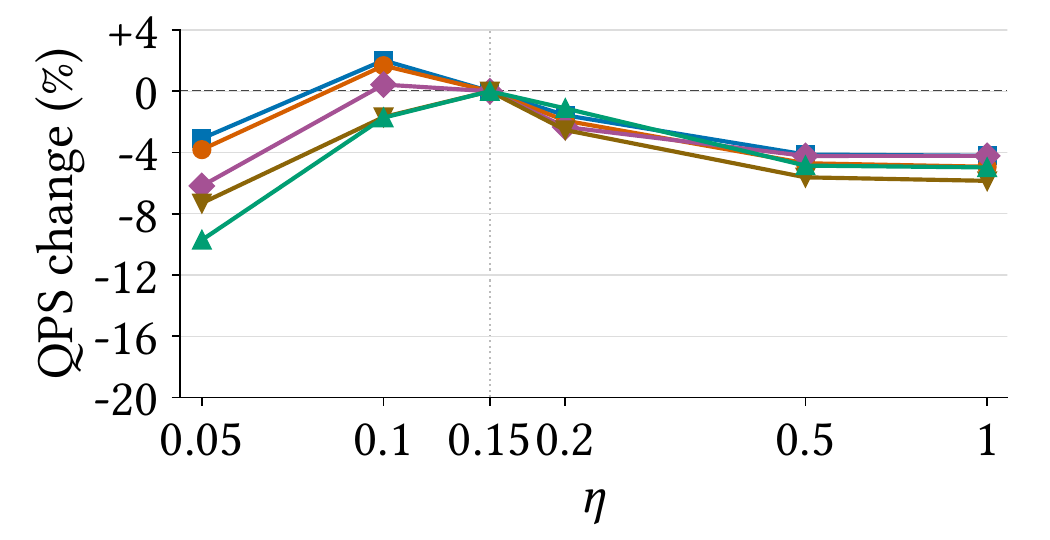}
    \caption{Vary $\eta$}\label{fig:ablationpara_b}
\end{subfigure}
    \end{tabular}

\caption{QPS change vs. $\beta$ and $\eta$ at Recall@100=0.97.}
\label{fig:ablationpara}
\vspace{-2mm}

\end{figure}

\stitle{Parameter Analysis} We evaluate the effects of $\beta$ and $\eta$. The scaling factor $\beta$ determines $\ell$ and, consequently, the sizes of the initial search states $\mathcal{R}$ and $\mathcal{C}$ in Eq.~\eqref{eq:entry-point-budget}. Figure~\ref{fig:ablationpara_a} reports the relative QPS change as $\beta$ varies from 0.2 to 1.0, with Recall@100 fixed at 0.97 and the default $\beta=0.6$ as the reference. Increasing $\beta$ initially improves QPS, especially on LAION and WebVid, but has little effect on the other datasets. QPS declines at $\beta=0.8$ and 1.0. This trade-off suggests that overly small initial states may miss scattered OOD neighbors, whereas overly large ones admit distant vectors. We therefore use $\beta=0.6$ for robust performance across datasets.
The scaling factor $\eta$ controls the window size $W$ in the progress-based stopping rule (Section~\ref{sec:stagnation-stop}). Figure~\ref{fig:ablationpara_b} reports the relative QPS change as $\eta$ varies from 0.05 to 1.0, at Recall@100 $=0.97$ and relative to the default $\eta=0.15$. QPS increases as $\eta$ rises from 0.05 to 0.15, then declines. A small $\eta$ makes $W$ too short and may stop the search prematurely; a large $\eta$ delays stopping and incurs unnecessary scans of stagnant tail candidates. We therefore use $\eta=0.15$, which performs robustly across datasets.

\section{Conclusion}

This paper presented \ours, a traversal-informed method for approximate nearest-neighbor search with OOD queries. For graph indexing, \ours replays historical queries on the graph using a small search width, identifying neighbors that are easily reached and those that are hard to reach. It proposes directed edges from reachable neighbors to missed neighbors, processing the latter in increasing distance from the query so that newly connected vertices help expose more distant ones. \ours scores proposed edges by how often they are either proposed or subsequently traversed, and retains the highest-utility edges. The graph is updated in batches, allowing later replayed queries to benefit from earlier additions. At query time, \ours retrieves nearby historical queries and uses their nearest base-vector neighbors to initialize the candidate and result sets, while it also applies a query-adaptive distance cutoff and progress-based stopping rule to improve search efficiency. Thereby, \ours uses observed traversal behavior to enhance both offline indexing and online search. Experiments on large-scale real-world datasets demonstrate that \ours improves the efficiency and accuracy of OOD ANNS while maintaining comparable index size and comparable or lower construction time. In the future, we plan to integrate \ours with vector quantization and disk-based indexes and further evaluate its dynamic update mechanisms under evolving workloads.




\bibliographystyle{ACM-Reference-Format}
\bibliography{sample-base}


\end{document}